\documentclass[
aps,
prd, 
reprint,
superscriptaddress,
nofootinbib,
floatfix,
]{revtex4-2}

\usepackage{graphicx}
\usepackage[usenames,dvipsnames,table,xcdraw]{xcolor}
\usepackage{xspace}
\usepackage{amsmath,amsfonts,amssymb,amsthm,bm}
\usepackage[varg]{txfonts} 
\usepackage{mathtools}
\usepackage[utf8]{inputenc}
\usepackage[normalem]{ulem}
\usepackage{makecell}
\usepackage{multirow}
\usepackage{float}
\usepackage{adjustbox}
\usepackage[caption=false]{subfig}
\usepackage{rotating}
\usepackage{dcolumn}
\usepackage{enumitem}
\usepackage{natbib}
\usepackage[htt]{hyphenat}
\xdefinecolor{mylinkcolor}{rgb}{0,0,0.7}
\usepackage[
	bookmarksnumbered, bookmarksopen, bookmarksopenlevel=2,
	breaklinks=true,
	colorlinks=true, filecolor=mylinkcolor, citecolor=mylinkcolor,
	linkcolor=mylinkcolor, urlcolor=mylinkcolor, menucolor=mylinkcolor,
]{hyperref}
\usepackage{orcidlink}

\usepackage{setspace}
\usepackage[hang]{footmisc} 
\allowdisplaybreaks

\graphicspath{ {fig/} }

\newcommand{\AEI}{\affiliation{Max Planck Institute for Gravitational Physics (Albert Einstein Institute), Am M\"uhlenberg 1, Potsdam 14476, Germany}}
\newcommand{\Maryland}{\affiliation{Department of Physics, University of Maryland, College Park, MD 20742, USA}}
\newcommand{\UBC}{\affiliation{Department of Physics \& Astronomy, University of British Columbia, Vancouver, BC V6T 1Z1, Canada}}
\newcommand{\UoN}{\affiliation{Nottingham Centre of Gravity \& School of Mathematical Sciences, University of Nottingham, University Park, Nottingham NG7 2RD, United Kingdom}}

\begin{document}

\title{Robust evidence for orbital eccentricity in GW200129}

\author{Lorenzo Pompili\,\orcidlink{0000-0002-0710-6778}}
\email{lorenzo.pompili@nottingham.ac.uk} \UoN

\author{Nihar Gupte\,\orcidlink{0000-0002-7287-5151}} \AEI \Maryland

\author{Aldo Gamboa\,\orcidlink{0000-0001-8391-5596}} \AEI

\author{Rhiannon Udall\,\orcidlink{0000-0001-6877-3278}} \UBC

\author{Alessandra Buonanno\,\orcidlink{0000-0002-5433-1409}} \AEI \Maryland


\begin{abstract}
GW200129 is one of the strongest candidates for a gravitational-wave signal from two black holes on an eccentric orbit.
However, a burst of instrumental noise (a glitch) in the LIGO Livingston detector overlaps the signal, and both the evidence for eccentricity and earlier claims of spin precession depend on how it is treated.
Using \texttt{SEOBNRv6EPHM}, a waveform model with both eccentricity and spin precession, we test the eccentric interpretation in three complementary ways.
First, we analyze the early and late parts of the signal separately and find consistent eccentricities, even without the Livingston data near the glitch, as expected for a physical eccentricity and not for an effect that mimics it only in the full signal.
Second, when we model the signal and the glitch jointly, eccentric models are strongly preferred over quasicircular (QC) ones, with $\log_{10}$ Bayes factors of $3.7$--$4.5$, and do not require a glitch.
QC models instead place one at the last close approach of the eccentric orbit.
Third, in simulations, the glitch estimated from the detector's auxiliary channels, added to a QC signal, produces neither eccentricity nor a glitch detection.
Added to an eccentric signal, it leads QC models to find a glitch like the one in GW200129, which absorbs the part of the signal they cannot describe.
Glitch reconstructions obtained jointly with a QC signal model, as is routine in LIGO--Virgo--KAGRA analyses, can therefore absorb part of the eccentric signal and weaken the evidence for it.
Every glitch treatment that does not rely on a QC signal model favors an eccentricity of $e \simeq 0.24$--$0.29$ at 10\,Hz, even accounting for the expected rarity of eccentric binaries ($\log_{10}$ odds of $1.3$--$3.4$).
These results provide robust evidence for orbital eccentricity in GW200129, the strongest to date for a gravitational-wave signal, and point to a binary formed through dynamical interactions.
\end{abstract}

\date{\today}

\maketitle

\section{Introduction}
\label{sec:intro}

How the binary black holes (BBHs) observed with gravitational waves (GWs) form is one of the main open questions of GW astronomy~\cite{Mandel:2018hfr, LIGOScientific:2026ctl}, and orbital eccentricity is one of the clearest discriminants between formation channels~\cite{Zevin:2021rtf}.
Binaries formed from isolated stellar binaries are circularized by GW emission long before they reach the frequency band of ground-based detectors~\cite{Peters:1964zz}, whereas dynamical interactions in dense star clusters~\cite{Samsing:2017xmd, Rodriguez:2017pec, Rodriguez:2018pss}, with a third body~\cite{Antonini:2012ad, Liu:2019gdc}, or in the disks of active galactic nuclei (AGNs)~\cite{Samsing:2020tda, Tagawa:2020jnc} can produce mergers that are still measurably eccentric in band.
Several candidates for signals from eccentric binaries have been reported~\cite{Romero-Shaw:2020thy, Gayathri:2020coq, Romero-Shaw:2022xko, Gupte:2024jfe, Planas:2025jny, Morras:2025xfu, Gupte:2026whi, Gamboa:2026ybr}, but none has been established confidently.

GW200129\_065458 (hereafter GW200129), one of the strongest of these candidates, is a GW signal from a BBH merger, observed by the two LIGO detectors, in Hanford (LHO) and Livingston (LLO), and by Virgo during the third LIGO--Virgo--KAGRA (LVK) observing run~\cite{LIGOScientific:2014pky, VIRGO:2014yos, KAGRA:2020tym, KAGRA:2021vkt, LIGOScientific:2026wfs}.
Its network signal-to-noise ratio (SNR) is $\simeq 26$, making it the loudest BBH signal observed in the first three LVK observing runs~\cite{KAGRA:2021vkt}.
GW200129 has also been studied for signs of spin precession, which occurs when the spins are not aligned with the orbital angular momentum: the orbital plane and the spins then precess around the total angular momentum.
In the LVK analysis~\cite{KAGRA:2021vkt}, which used quasicircular (QC, i.e., noneccentric), spin-precessing waveform models, the support for spin precession depended on the model: strong with \texttt{IMRPhenomXPHM}~\cite{Pratten:2020ceb}, but not with \texttt{SEOBNRv4PHM}~\cite{Ossokine:2020kjp}.
Analyses with the QC, spin-precessing surrogate model \texttt{NRSur7dq4}~\cite{Varma:2019csw}, more accurate for such binaries, found strong evidence for spin-induced orbital precession~\cite{Hannam:2021pit}, the first claimed measurement of spin precession in an individual BBH signal.

The interpretation is complicated by a burst of transient, non-Gaussian noise (a \emph{glitch}) in LLO that overlaps the signal.
In the third observing run, $\simeq 20\%$ of the GW signals required some form of glitch mitigation~\cite{Davis:2022ird}; glitches also affected the binary neutron star signal GW170817~\cite{Pankow:2018qpo}, and their origin is not always identified~\cite{Glanzer:2022avx, LIGO:2024kkz}.
For GW200129 the cause is known: a malfunctioning 45\,MHz electro-optic modulator in LLO made the control system of the detector move its mirrors in response to a disturbance that was not present~\cite{KAGRA:2021vkt, Davis:2022ird, Payne:2022spz}.
The resulting excess noise was recorded by several auxiliary radio-frequency sensors~\cite{Payne:2022spz, Macas:2023wiw}.
Two kinds of treatment have been used for this glitch: subtracting an estimate built from these auxiliary channels, which makes no assumption about the GW signal, and modeling the glitch from the strain data jointly with the signal, which requires a model of the signal.
The analyses of Ref.~\cite{Hannam:2021pit} used the LLO data released in the third Gravitational-Wave Transient Catalog (GWTC-3)~\cite{KAGRA:2023pio}, from which the glitch had been subtracted with the \texttt{gwsubtract} method~\cite{KAGRA:2021vkt, Davis:2022ird}.
This method models the coupling between a single witness channel and the strain data as linear and stationary~\cite{Allen:1999wh}; GW200129 was its first application to a targeted glitch subtraction, and its systematic uncertainties were not quantified~\cite{Payne:2022spz, Macas:2023wiw}.
The nonlinear noise subtraction (NLSUB) of Ref.~\cite{Macas:2023wiw} instead uses a neural network to model the nonlinear coupling of three witness channels, and removes more of the excess power.

In contrast, Ref.~\cite{Payne:2022spz} modeled the glitch from the strain data alone, jointly with the GW signal, using \texttt{BayesWave}~\cite{Cornish:2014kda, Chatziioannou:2021ezd, Hourihane:2022doe} with sine-Gaussian wavelets for the glitch and the QC, aligned-spin (i.e., nonprecessing) model \texttt{IMRPhenomD}~\cite{Khan:2015jqa} for the signal.
Reanalyzing the resulting glitch-subtracted data with \texttt{NRSur7dq4}, they found that the evidence for precession depends on the glitch reconstruction and comes entirely from the LLO data at 20--50\,Hz.
More recent joint signal-and-glitch analyses built on \texttt{Bilby}~\cite{Ashton:2018jfp, Romero-Shaw:2020owr}, which use \texttt{NRSur7dq4} directly as the signal model, reached different conclusions depending on the glitch model: Ref.~\cite{Hoy:2026dkr} found the precession measurement robust, whereas Ref.~\cite{Cheung:2026myt} found much weaker evidence for it.
In the latter, strong evidence remained with \texttt{IMRPhenomXPHM}, a difference attributed to waveform systematics.

The same data have also been interpreted as evidence for orbital eccentricity: analyses with eccentric, aligned-spin waveform models found support for it in the source of GW200129~\cite{Gupte:2024jfe, Planas:2025jny, Malagon:2026uev, Pompili:2026yxq, Maurya:2026wly}.
Unlike the evidence for spin precession, the evidence for eccentricity remains positive for every glitch mitigation considered, although its strength depends on the mitigation, and, once realistic prior odds of eccentric mergers are included, not every mitigation yields a confident claim~\cite{Gupte:2024jfe}.

Eccentricity modulates the amplitude and frequency of the signal on the orbital timescale, with bursts of radiation at each periastron passage, whereas spin precession modulates them on the longer precession timescale.
Over the few cycles that the signal from a high-mass binary spends in the sensitive band, the two effects can be partially degenerate~\cite{Romero-Shaw:2022fbf, CalderonBustillo:2020xms, Tibrewal:2026jci}.
A model that includes only one of them can therefore absorb the imprint of the other, and distinguishing them requires a model that includes both.
Analyses of GW200129 with such models found support for eccentricity~\cite{Chiaramello:2025bhi, Gamboa:2026ybr}.
In particular, the analyses with the effective-one-body (EOB) model \texttt{SEOBNRv6EPHM}~\cite{Gamboa:2026ybr} favored eccentricity over the QC, spin-precessing hypothesis for all six glitch treatments considered: no mitigation, \texttt{gwsubtract}, NLSUB, and three fair draws from the \texttt{BayesWave} glitch posterior of Ref.~\cite{Payne:2022spz}.
With eccentricity included, no treatment strongly supported precession.
The support for eccentricity was much weaker for the \texttt{BayesWave} reconstructions than for the other three treatments~\cite{Gamboa:2026ybr}.
The \texttt{BayesWave} reconstructions were obtained assuming a QC, aligned-spin signal, so part of the eccentric signal power may have been absorbed into the glitch model.
The \texttt{gwsubtract} and NLSUB estimates do not depend on a signal model, but neither removes the glitch completely~\cite{Macas:2023wiw}.
Thus, the glitch remained the one alternative to an eccentric source that the analyses of Ref.~\cite{Gamboa:2026ybr} could not exclude.
In this paper we ask whether the glitch, or its treatment, produces, inflates, or weakens the evidence for eccentricity.

\begin{figure*}[t]
\includegraphics[width=\textwidth]{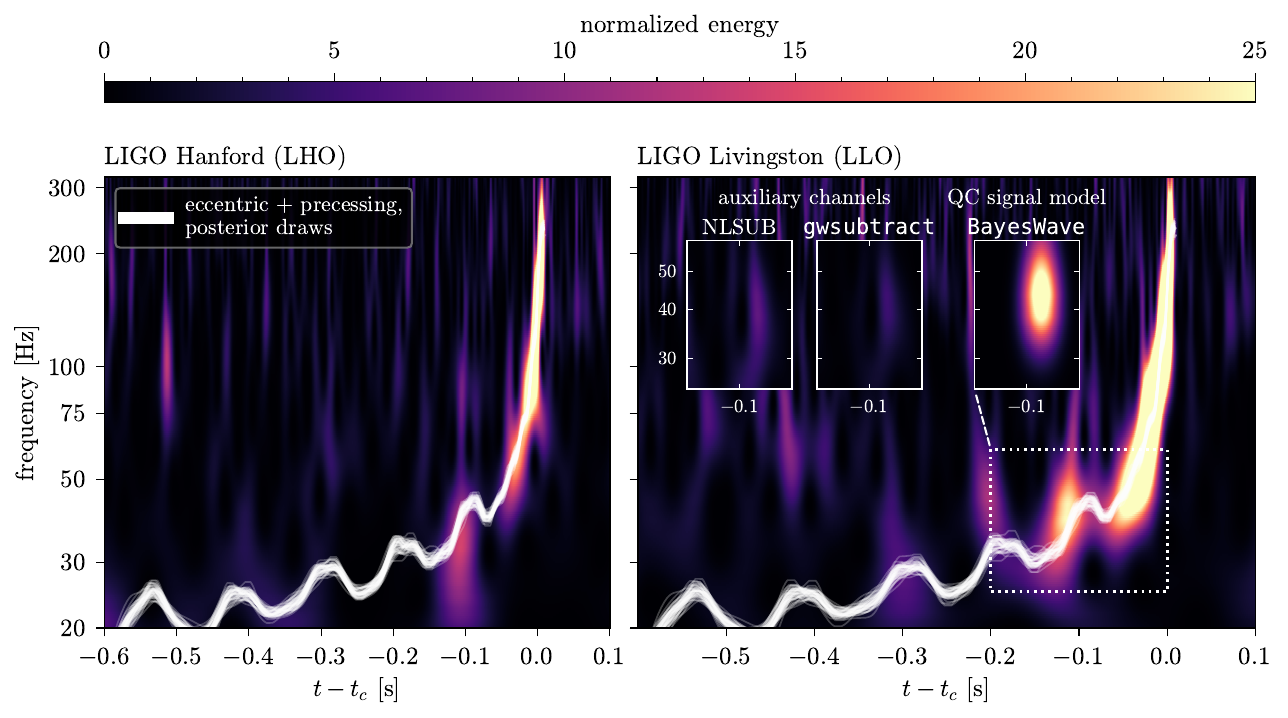}
\caption{Morlet-wavelet scalograms of the unmitigated data around GW200129 in LIGO Hanford (LHO, left) and LIGO Livingston (LLO, right), with the energy normalized to the median noise level at each frequency.
The white curves are the instantaneous frequency of the signal in each detector for posterior draws of the eccentric + precessing (\texttt{SEOBNRv6EPHM}) analysis of the NLSUB data of Ref.~\cite{Gamboa:2026ybr}; times are measured from the merger time $t_c$ in each detector.
The insets show, in the region of the dotted box and on the same color scale, the glitch removed by the auxiliary-channel mitigations NLSUB and \texttt{gwsubtract} (the difference between the unmitigated and the mitigated data), and the glitch reconstructed by \texttt{BayesWave} jointly with a QC, aligned-spin signal model (draw A, the loudest of the three fair draws of Ref.~\cite{Payne:2022spz}).
In LLO, the excess power peaks at $t - t_c \simeq -0.11$\,s, $\simeq 0.03$\,s before the last resolved periastron passage of the eccentric signal, and is weaker at the passage itself; since the energies of overlapping components do not add, this is consistent with the glitch interfering constructively with the signal before the passage and destructively at it.}
\label{fig:scalogram}
\end{figure*}

Figure~\ref{fig:scalogram} illustrates the problem.
In LLO, the glitch adds excess power at 20--50\,Hz over the last $\simeq 0.25$\,s of the inspiral.
In the same time and frequency range, the frequency of the eccentric signal inferred in Ref.~\cite{Gamboa:2026ybr} rises and falls at each periastron passage, and the strongest excess power lies around the last resolved passage.
A QC signal, whose frequency increases monotonically, cannot follow these oscillations.
A glitch reconstructed jointly with a QC signal model is correspondingly louder there than the glitch identified with auxiliary channels, by up to a factor of $\simeq 2$ in SNR (insets of the right panel of Fig.~\ref{fig:scalogram}): the same excess power can be read as a glitch, as eccentricity, or as both.
Reference~\cite{Payne:2022spz} also noted that the \texttt{BayesWave} glitch is louder than the \texttt{gwsubtract} estimate, and interpreted this as tentative evidence that \texttt{gwsubtract} undersubtracts the glitch.
Our results offer another explanation: the \texttt{BayesWave} glitch absorbs part of the eccentric signal.

More generally, a glitch reconstruction is only an estimate: subtracting a single one ignores its uncertainty, and can leave residual power that biases the inferred source parameters~\cite{Powell:2018csz, Ghonge:2023ksb}.
Inferring the glitch and the signal jointly accounts for this uncertainty and typically recovers the source parameters more accurately~\cite{Hourihane:2022doe, Udall:2025bts, Malz:2025xdg}.
Accounting for this uncertainty can change conclusions about eccentricity: for GW190701\_203306, Ref.~\cite{Gupte:2026whi} repeated an eccentric, aligned-spin analysis with each of 100 glitch reconstructions subtracted in turn and combined the results, and found that the $\log_{10}$ Bayes factor for eccentricity drops to $0.4$, from $3.7$ with a single reconstruction subtracted.
However, as for GW200129, those glitch reconstructions were obtained jointly with a QC signal model.
Joint inference reduces the bias that an imperfect glitch model causes in the source parameters, but not necessarily the reverse: if the signal model is incomplete (i.e., the likelihood is misspecified), the part of the signal it cannot describe can be absorbed by the glitch model, biasing the glitch reconstruction, the source parameters, or both.
For eccentricity, how much of the signal is absorbed in this way, and whether the glitch and the eccentricity can be distinguished, have not been quantified.
For GW200129, Ref.~\cite{Cheung:2026myt} inferred the signal and the glitch jointly, but only with QC signal models, whereas Ref.~\cite{Gamboa:2026ybr} included eccentricity and spin precession, but analyzed only data from which the glitch had already been subtracted.
Here we combine the two, in the first joint analysis of the GW signal and the glitch with an eccentric, spin-precessing signal model.
We complement it with time-domain consistency tests, and with analyses of synthetic signals that show how much of an eccentric signal a glitch fitted jointly with a QC signal model can absorb.

After describing the data, the signal models, and the inference methods in Sec.~\ref{sec:methods}, we address the following questions, with complementary approaches:
\begin{enumerate}[label=(\roman*)]
  \item Is the eccentricity inferred from different portions of the GW200129 data consistent, and does it rely on the LLO data around the glitch?
  We answer this with time-domain analyses that remove data before or after a given time, in both detectors or in LLO only (Sec.~\ref{sec:td}).
  A physical eccentricity should be measured consistently from different portions of the signal, unlike an effect that mimics it only in an analysis of the full signal.
  \item Which signal model do the data prefer when each is free to fit a glitch, and where do the models place it?
  We answer this with joint signal-and-glitch inference on the unmitigated LLO data (Sec.~\ref{sec:joint}).

  \item Can unmodeled eccentricity be mistaken for a glitch, and can a glitch like the one affecting GW200129 be mistaken for eccentricity?
  We answer this with injections of synthetic signals, with and without a glitch.
  We also build a background of QC signals in the real LLO data affected by the same modulator fault, to measure how often this noise alone produces a preference for eccentricity (Sec.~\ref{sec:injections}).

\end{enumerate}

All three approaches lead to the same conclusion: the eccentricity of the source of GW200129 is robust to the treatment of the glitch.
The eccentricity inferred from data before and after a range of cut times is consistent, and it is almost unchanged when the LLO data around the glitch are removed.
When every signal model is free to fit a glitch, the eccentric models are strongly preferred, also for realistic prior odds of eccentric mergers, and recover an eccentricity consistent with that from the auxiliary-channel mitigations.
They do not require a glitch: the glitch identified with the auxiliary channels is too quiet and too spread out in time to be fitted from the strain data alone.
A glitch does not mimic eccentricity in our simulations.
In simulations without noise, the NLSUB estimate of the glitch, added to a QC signal, is found by neither the eccentric nor the QC analysis, and does not produce eccentricity.
In the real, unmitigated noise of LLO, a QC signal reaches the preference for eccentricity of GW200129 in only one of 230 glitch-affected segments, which contains a far louder glitch.
Finally, once eccentricity is included, we do not find strong evidence for spin precession for any glitch treatment.

The reverse confusion does occur: the eccentric signal partly mimics a glitch for QC models.
Added to an eccentric signal, the NLSUB estimate of the glitch reproduces the glitch that QC models find in GW200129, at the last resolved periastron passage.
This glitch is louder than the injected one, since more than half of its SNR comes from the part of the eccentric signal that the QC models cannot reproduce, consistent with the \texttt{BayesWave} reconstructions of GW200129 being louder than the auxiliary-channel estimates (Fig.~\ref{fig:scalogram}).
Glitch reconstructions obtained jointly with a QC signal model can therefore absorb part of the eccentric signal and weaken the evidence for eccentricity.
The same can happen for any effect missing from the signal model fitted together with a glitch, such as environmental effects or deviations from general relativity.

We conclude by discussing the astrophysical implications of the measured eccentricity (Sec.~\ref{sec:astro}) and the robustness and broader implications of our results (Sec.~\ref{sec:discussion}), and summarize them in Sec.~\ref{sec:conclusions}.
Appendix~\ref{app:params} lists the source parameters of GW200129, Appendix~\ref{app:td} shows the signal reconstructions of the time-domain analyses, Appendix~\ref{app:inj} compares the posteriors of the injection with the eccentric signal and the glitch with those of GW200129, and Appendix~\ref{app:capture} examines the single--single GW capture hypothesis for the source of GW200129.

\section{Methods}
\label{sec:methods}

\subsection{Data and glitch treatments}

We analyze the LHO and LLO strain data around GW200129 from the Gravitational Wave Open Science Center (GWOSC), with the released power spectral densities (PSDs) and calibration envelopes~\cite{KAGRA:2023pio}.
We exclude Virgo: its data contribute little to the SNR and are affected by data-quality issues.
Analyzed alone, the Virgo data point to a much heavier binary, inconsistent with the LHO and LLO data~\cite{Payne:2022spz}, but because of their low SNR, excluding them from the network analysis leaves the posteriors on the intrinsic parameters essentially unchanged.
For the joint signal-and-glitch analyses we use the \emph{unmitigated} LLO data, i.e., the GWOSC strain data from which the glitch has not been subtracted.
The time-domain analyses of Sec.~\ref{sec:td} instead use the two auxiliary-channel mitigations, \texttt{gwsubtract}~\cite{KAGRA:2021vkt, Davis:2022ird} and NLSUB~\cite{Macas:2023wiw}, which are independent of any signal model.
Neither method removes the excess power completely (see Fig.~4 of Ref.~\cite{Macas:2023wiw}), so the mitigated data contain a residual glitch of unknown shape.
We therefore model the glitch jointly with the signal in the unmitigated data, and test the mitigated data for consistency by cutting them in time (Sec.~\ref{sec:td}).
Section~\ref{sec:background} tests whether such residuals can mimic eccentricity, using unmitigated glitches as a conservative upper bound.

We model the data of each detector as $d = h(\theta) + \mathfrak{n}$, where $h(\theta)$ is the GW signal with parameters $\theta$ and $\mathfrak{n}$ is Gaussian noise with PSD $S_n(f)$; in the joint analyses of Sec.~\ref{sec:joint_methods}, the LLO data also contain a glitch, $d = h + g + \mathfrak{n}$.
The likelihood is
\begin{equation}
\begin{split}
\ln \mathcal{L}(d \,|\, \theta) &= -\tfrac{1}{2} \sum \langle d - h(\theta) \,|\, d - h(\theta) \rangle + \text{const}, \\
\langle a \,|\, b \rangle &= 4\,{\rm Re} \int_0^\infty \frac{\tilde a^*(f)\, \tilde b(f)}{S_n(f)}\, {\rm d}f,
\end{split}
\label{eq:likelihood}
\end{equation}
where the sum runs over the detectors.
The optimal SNR of a signal is $\langle h \,|\, h \rangle^{1/2}$, and its matched-filter SNR in the data is $\langle d \,|\, h \rangle / \langle h \,|\, h \rangle^{1/2}$.
The time-domain analyses of Sec.~\ref{sec:td} evaluate the same likelihood in the time domain, with the noise covariance matrix in place of the PSD; the joint analyses of Sec.~\ref{sec:joint} replace $h$ by $h + g$.
For a signal model with prior $\pi(\theta)$, the evidence is $\mathcal{Z} = \int \mathcal{L}(d \,|\, \theta)\, \pi(\theta)\, {\rm d}\theta$, and the Bayes factor between two models is the ratio of their evidences, $\mathcal{B} = \mathcal{Z}_1 / \mathcal{Z}_2$.

\subsection{Signal models and priors}

Our main signal model is \texttt{SEOBNRv6EPHM}~\cite{Gamboa:2026ybr}, an EOB model for BBHs on generic orbits, i.e., eccentric and spin-precessing.
We use four signal models, which we label by their physical content:
\begin{itemize}
  \item eccentric + precessing (\texttt{SEOBNRv6EPHM}), the full model;
  \item eccentric, aligned spins (\texttt{SEOBNRv6EHM})~\cite{Gamboa:2026jht}, its aligned-spin limit, with spins parallel to the orbital angular momentum;
  \item QC + precessing (\texttt{SEOBNRv6EPHM}, $e = 0$), its QC limit;
  \item QC + precessing (\texttt{NRSur7dq4}), the QC, spin-precessing numerical-relativity (NR) surrogate model of Ref.~\cite{Varma:2019csw}, which underpins the precession claims above.
\end{itemize}
We summarize the spins with the effective spin $\chi_{\rm eff}$, the mass-weighted projection of the dimensionless spins onto the orbital angular momentum~\cite{Racine:2008qv,Ajith:2009bn}, and the effective precessing spin $\chi_{\rm p}$~\cite{Schmidt:2014iyl}, which measures the in-plane spin components.

The eccentricity and the anomaly, which gives the position of the binary along its orbit, are gauge dependent and not uniquely defined in general relativity, and both evolve during the inspiral.
\texttt{SEOBNRv6EPHM} uses the eccentricity $e$ and the relativistic anomaly of a Keplerian parametrization of the orbit~\cite{Gamboa:2026ybr}, which in all our analyses we specify at an orbit-averaged $(2,2)$-mode frequency of 10\,Hz.
The waveforms are extended backward in time from this point to capture the power emitted at early periastron passages~\cite{Gamboa:2026ybr, Pompili:2026yxq}.
We quote the eccentricity parameter of the model: for GW200129, it agrees within the measurement precision with the waveform-based eccentricity $e_{\rm gw}$~\cite{Ramos-Buades:2022lgf, Shaikh:2023ypz, Shaikh:2025tae}, as shown in Ref.~\cite{Gamboa:2026ybr}.
We use both a uniform prior $e \in [0, 0.8]$ and a log-uniform prior $e \in [10^{-4}, 0.8]$.
The other priors follow Ref.~\cite{Cheung:2026myt}.
In particular, all frequency-domain analyses restrict the mass ratio $q = m_2/m_1$, with component masses $m_1 \geq m_2$, to $q \geq 1/6$ and the detector-frame total mass to $M > 60\,M_\odot$, to stay within the region of validity of \texttt{NRSur7dq4} (trained up to $1/q = 4$ and validated by extrapolation to $1/q = 6$~\cite{Varma:2019csw}).
These bounds do not truncate the posteriors in any analysis.
We generate \texttt{NRSur7dq4} waveforms over their full length (obtained by setting the starting frequency to $f_{\rm min} = 0$ in \texttt{LALSimulation}~\cite{lalsuite}).
For the luminosity distance, instead of the power law of Ref.~\cite{Cheung:2026myt}, we use a prior uniform in comoving volume and in source-frame time as in Ref.~\cite{Gamboa:2026ybr}.\footnote{Our analyses also differ from those of Ref.~\cite{Cheung:2026myt} in other settings: we use the PSD of the original LVK analysis~\cite{KAGRA:2021vkt} rather than a PSD estimated from the data around the event using Welch's method, 8\,s rather than 4\,s of data, a lower waveform starting frequency to fully capture the higher-multipole content of the signal, and we marginalize over the detector calibration uncertainty.}

The odds of the eccentric over the QC hypothesis are $\mathcal{O} = (\mathcal{R}_{\rm e}/\mathcal{R}_{\rm qc})\,\mathcal{B}$, where the prior odds are the relative merger rates of eccentric, $\mathcal{R}_{\rm e}$, and QC, $\mathcal{R}_{\rm qc}$, binaries.
Following Refs.~\cite{Gupte:2024jfe,Gupte:2026whi}, we count as eccentric the binaries with $e > 0.05$ at 10\,Hz, which are measurably eccentric at design sensitivity for a GW150914-like source~\cite{Lower:2018seu}.
References~\cite{Gupte:2024jfe,Gupte:2026whi} estimated the corresponding rates by combining the fractional rates of eccentric mergers expected in the galactic-nuclei, globular-cluster, young-star-cluster, and isolated-binary channels, and obtained prior odds $\mathcal{R}_{\rm e}/\mathcal{R}_{\rm qc} \simeq 0.006^{+0.023}_{-0.005}$ (median and 95\% credible interval of the induced prior on the ratio).
Multiplying the Bayes factor for a uniform prior on $e$ by these prior odds is approximately equivalent to adopting a prior that places a fraction $\mathcal{R}_{\rm qc}/(\mathcal{R}_{\rm e} + \mathcal{R}_{\rm qc})$ of its weight at $e < 0.05$, where the signal is indistinguishable from a QC one, and spreads the rest uniformly above~\cite{Gupte:2026whi}.
The log-uniform prior instead already places 69\% of its weight at $e < 0.05$, which lowers its Bayes factors by $\log_{10}(1/0.31) \simeq 0.5$.

\subsection{Time-domain inference}
\label{sec:td_methods}

To test which parts of the data drive the eccentricity measurement, we use the time-domain inference framework of Refs.~\cite{Isi:2021iql, Miller:2023ncs, Miller:2025eak}, implemented in the \texttt{tdinf} code~\cite{tdinf}.
In this framework the likelihood is evaluated directly on the time series, so that data before or after a given time can be removed exactly.
In each detector, the likelihood of Eq.~\eqref{eq:likelihood} takes the form $\ln \mathcal{L} = -\frac{1}{2} (d - h)^{\rm T} C^{-1} (d - h) + \text{const}$, where $d$ and $h$ are the data and the signal model on the analyzed time samples only, and $C$ is the noise covariance matrix restricted to those samples~\cite{Isi:2021iql}.
For stationary noise, $C$ is a Toeplitz matrix, $C_{ij} = R(|t_i - t_j|)$, whose first row is the noise autocovariance function $R$, obtained from the PSD by an inverse Fourier transform.
We take advantage of the Gohberg--Semencul representation of $C^{-1}$ to accelerate likelihood evaluations~\cite{Sharma:2026wqw}.

Since the goal of these analyses is to determine which parts of the data are informative on the eccentricity, we use only the uniform prior on $e$.
The other priors and settings differ slightly from those of the frequency-domain analyses, as in Refs.~\cite{Miller:2023ncs, Udall:2024ovp}.
The priors are uniform in detector-frame total mass ($50$--$100\,M_\odot$), mass ratio ($q \geq 1/8$), luminosity distance ($100$--$5000$\,Mpc), and spin magnitudes, isotropic in the spin and orbital orientations and in sky position, and Gaussian in the geocenter time around its reference value, with a standard deviation of $0.01$\,s~\cite{tdinf}.
The time-domain analyses do not marginalize over calibration uncertainties, analyze $4$\,s of data, and sample with the ensemble Markov chain Monte Carlo sampler \texttt{emcee}~\cite{Foreman-Mackey:2012any}, using 1024 walkers and 50\,000 steps.
Despite these differences, we find that the time- and frequency-domain analyses of the full data give consistent results (Sec.~\ref{sec:td}).

We use \texttt{SEOBNRv6EPHM} and cut the data at times $t_{\rm cut} \in \{-0.2, -0.15, -0.1, -0.05, 0\}$\,s relative to the merger time $t_c$, defined as the geocenter time of the maximum-likelihood sample of a reference analysis (the frequency-domain \texttt{SEOBNRv6EPHM} analysis of the same data~\cite{Gamboa:2026ybr}), with each detector cut at its own arrival time.
For each cut we analyze separately the data before (``pre-cut'') and after (``post-cut'') $t_{\rm cut}$.
We apply the cut either in both detectors, or in LLO only, keeping the full LHO data.

Removing the data before or after $t_{\rm cut}$ in both detectors tests whether the eccentricity inferred from different portions of the signal is consistent.
Tests of this kind are checks against false positives: an effect that mimics eccentricity in an analysis of the full signal, such as a glitch, waveform systematics, or another physical effect, would not in general produce consistent eccentricity measurements from different portions of the signal~\cite{Bhat:2025lri}.
The inspiral-merger-ringdown consistency test (IMRCT) of general relativity is based on the same idea, comparing the remnant properties inferred from the low- and high-frequency parts of a signal~\cite{Ghosh:2016qgn, Ghosh:2017gfp} (see also Ref.~\cite{Prasad:2026imj} for a time-domain approach and Ref.~\cite{Copparoni:2025vty} for a related test of environmental effects).
For eccentricity, the eccentricity evolution consistency test (EECT)~\cite{Bhat:2025lri} raises both the lower cutoff frequency and the eccentricity reference frequency from 10\,Hz to higher values, discarding the data below, and compares the eccentricity measured at each frequency with the 10\,Hz value evolved to that frequency with a third-order post-Newtonian expression.

Our time-domain test follows a similar logic, with three differences.
First, it cuts the data in time rather than in frequency.
For an eccentric binary, the instantaneous GW frequency does not increase monotonically: it is higher at each periastron passage, where the orbital velocity is largest, and lower at apastron.
A frequency cut therefore does not separate the signal in time: it keeps the periastron passages whose frequency exceeds the cutoff and removes the apastron phases between them.
A time cut can instead be tied directly to the source dynamics, e.g., to the time of a specific periastron passage.
Second, we always quote the eccentricity at the same reference frequency, 10\,Hz, and the evolution between the data segments is described by the full inspiral-merger-ringdown model: no separate law for the evolution of the eccentricity is assumed.
Third, as in the IMRCT and unlike the EECT, we analyze both the data before and the data after each cut, which gives two measurements from disjoint data.

Removing the data before or after $t_{\rm cut}$ only in LLO instead tests whether the measurement relies on the LLO data around the glitch.
Time- and frequency-domain cuts of this kind have been used to find which data drive a measurement when the signal overlaps a glitch.
For example, Ref.~\cite{Udall:2024ovp} combined time- and frequency-domain cuts with joint signal-and-glitch inference to show that the spin measurement for GW191109\_010717, whose data are affected by scattered-light glitches in both LIGO detectors, relies on LLO data coincident with a glitch.
For GW200129, Ref.~\cite{Payne:2022spz} raised the low-frequency cutoff in LLO from 20 to 70\,Hz, keeping the full LHO data, and found that the evidence for spin precession comes from the LLO data at 20--50\,Hz.
Reference~\cite{Maurya:2026wly} raised the low-frequency cutoff in LLO to 50\,Hz and found that the evidence for eccentricity also comes from the LLO data at 20--50\,Hz.
This is also the case for an eccentric signal with the parameters of GW200129 injected in zero noise, since the eccentricity is largest in the early inspiral.
Since the glitch overlaps the signal in this band, raising the cutoff removes both: such a test identifies which data drive the evidence, but not whether the evidence comes from the glitch or from the signal.
In our test, the pre-cut and post-cut LLO data contain different parts of the signal and of the glitch, including data in which the glitch is negligible.

\subsection{Joint signal-and-glitch inference}
\label{sec:joint_methods}

We infer the signal and the glitch jointly with \texttt{bilby\_glitch}~\cite{Cheung:2026myt}, which builds on \texttt{Bilby}~\cite{Ashton:2018jfp, Romero-Shaw:2020owr} and on its transdimensional extension \texttt{tBilby}~\cite{Tong:2024ipe}.
We model the glitch in LLO as a sum of $n$ sine-Gaussian wavelets, each described by its central time and frequency, quality factor, phase, and SNR.
The number of wavelets, $n \in \{0, \dots, 3\}$, is itself a free parameter with a uniform prior, so that the data can decide whether a glitch is present and how complex it is.\footnote{A posterior that favors $n = 0$ means that the data do not require a glitch in addition to the signal model, not that no glitch is present: a glitch that is too weak or too spread out in time to be captured by a single wavelet is treated as part of the noise (Sec.~\ref{sec:joint}).}
We sample $n$ as a discrete parameter together with the parameters of all three possible wavelets.
The parameters of the wavelets beyond the $n$th (``ghost'' parameters) are drawn from their prior but do not enter the likelihood.
A standard nested sampler can then explore models of different dimension in a single run, and yields directly the posterior on $n$ and the evidence marginalized over $n$~\cite{Tong:2024ipe}.
Bayes factors between signal models therefore compare each signal model together with a glitch of unknown complexity, including no glitch.
This sampling approach serves the same purpose as the reversible-jump Markov chain Monte Carlo of \texttt{BayesWave}~\cite{Cornish:2014kda, Chatziioannou:2021ezd, Hourihane:2022doe}.

Each wavelet has a central frequency $f_i \in [20, 50]$\,Hz, a quality factor $Q_i \in [1, 40]$, a central time within $\pm 0.2$\,s of the trigger time (the GPS time of the LVK detection, $\simeq 0.03$\,s after $t_c$), a phase, and an SNR $\rho_i \in [0, 20]$.
To avoid label switching between otherwise identical wavelets, the SNRs have an order-statistics prior that sorts the wavelets in decreasing SNR~\cite{Tong:2024ipe, Cheung:2026myt}, so that $\rho_0$ is the SNR of the loudest wavelet.
We sample with the nested sampler \texttt{dynesty}~\cite{Speagle:2019ivv}, using 5000 live points and two independent runs per analysis, over 8\,s of data and the frequency range 20--896\,Hz, with the joint likelihood marginalized over the luminosity distance~\cite{Cheung:2026myt}.

We checked that these choices do not affect our conclusions.
Exploratory joint runs allowing up to five wavelets found no support for more than three, and in the final runs $P(n = 3) \leq 0.03$, so the cap on $n$ is not restrictive.
Runs with narrower priors on the wavelet parameters, which make it easier to fit a wavelet, gave similar results; a wider prior would instead increase the Occam penalty of each wavelet, making a glitch harder to fit~\cite{Udall:2025bts}.
We also injected, in zero noise, a loud wavelet ($\rho_0 = 10$, central frequency 30\,Hz, quality factor $Q = 10$, and central time 0.1\,s before merger) together with an eccentric, spin-precessing signal with parameters comparable to those of GW200129 ($e = 0.28$ at 10\,Hz), or with the same signal without eccentricity, and analyzed both with the eccentric + precessing model.
In both cases, the wavelet is found in all posterior samples, with time, frequency, quality factor, and SNR consistent with the injected values.
The eccentric signal is recovered as eccentric, with the injected eccentricity within the 90\% credible interval, and the other as QC, with $e \lesssim 0.1$.

\section{Time-domain analyses}
\label{sec:td}

\begin{figure*}[t]
\includegraphics[width=\textwidth]{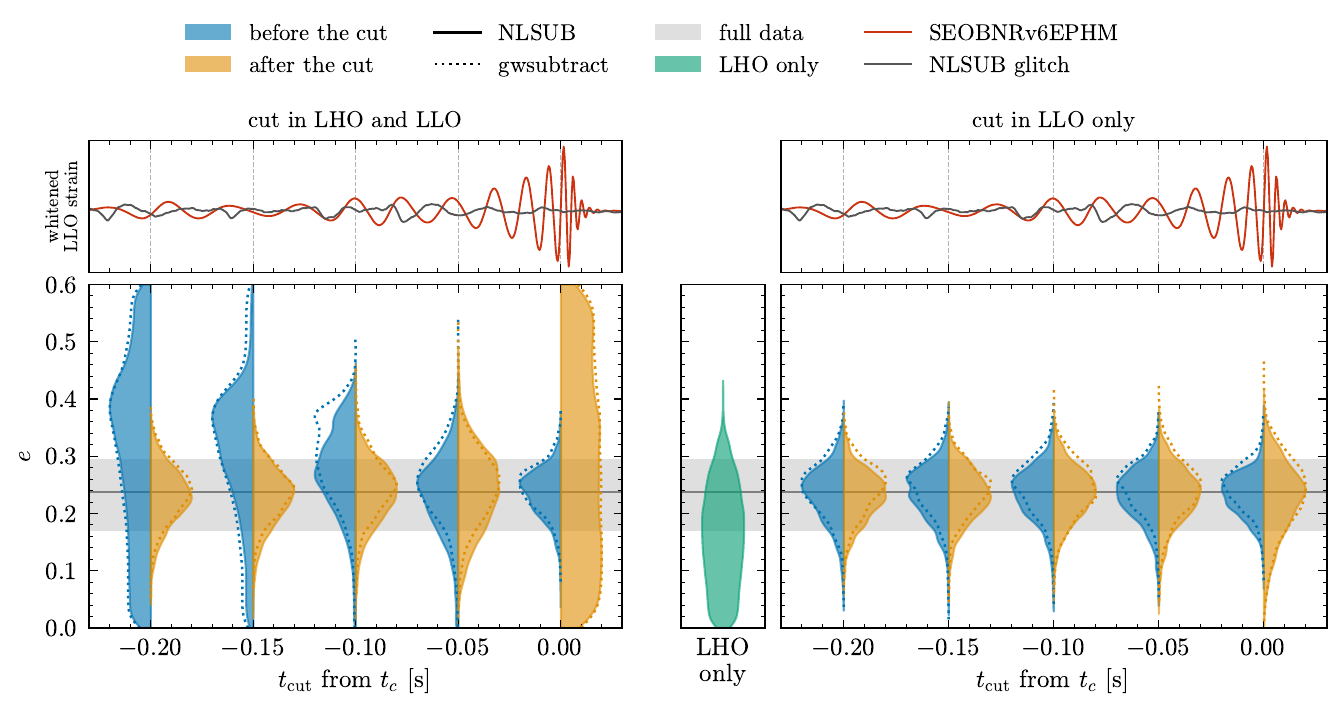}
\caption{Eccentricity posteriors from the time-domain analyses against the cut time $t_{\rm cut}$, measured from the merger time $t_c$ in each detector: data before the cut (blue, left half of each violin) and after it (orange, right half), for the NLSUB (filled) and \texttt{gwsubtract} (dotted) LLO data.
Left: cut applied in both detectors.
Right: cut applied in LLO only, keeping the full LHO data; the green violin is the posterior from the analysis of the LHO data alone.
The gray band and line are the 90\% credible interval and the median from the full analysis, using the NLSUB data for LLO.
Top: whitened LLO strain of the maximum-likelihood \texttt{SEOBNRv6EPHM} signal from the frequency-domain analysis of the NLSUB data~\cite{Gamboa:2026ybr} (red) and of the NLSUB estimate of the glitch (gray), i.e., the difference between the unmitigated and the NLSUB data.
}
\label{fig:td}
\end{figure*}

Figure~\ref{fig:td} summarizes the time-domain results, and Figs.~\ref{fig:td_both} and~\ref{fig:td_L1} in Appendix~\ref{app:td} show the eccentricity posteriors together with the signal reconstructions for each cut.
We take the NLSUB data as our main data set and show the \texttt{gwsubtract} data for comparison: the eccentricity posteriors from the two agree closely for every cut (Fig.~\ref{fig:td}).
For the full data, the time-domain analyses give $e = 0.24^{+0.06}_{-0.07}$ (NLSUB; median and 90\% credible interval), consistent with the frequency-domain analyses of the same data~\cite{Gamboa:2026ybr}.

\emph{The eccentricity is consistent across all cuts.}
With the cut in both detectors, the posteriors show the expected exchange of information between early and late data.
The early inspiral alone, i.e., all the data before $-0.2$\,s, barely constrains $e$; data up to $\simeq -0.1$\,s are enough to measure it; and the data after merger alone are uninformative.
This is expected, since the \texttt{SEOBNRv6EPHM} model does not include eccentricity effects in the merger-ringdown~\cite{Gamboa:2026ybr}, and in NR simulations these effects remain at the percent level even for moderate eccentricities~\cite{Nee:2025zdy}.
Most of the information on $e$ comes from the last $\simeq 0.2$\,s of the inspiral, more than its share of the SNR would suggest: the data before $-0.05$\,s, with an SNR of only $\simeq 9$, constrain $e$ as well as the data after it, with an SNR of $\simeq 23$.
Every posterior that constrains $e$ agrees with the full-data value, and the pre-cut and post-cut posteriors, which use disjoint data, are consistent with each other to better than $1\sigma$ at every cut.
The other parameters (masses, spins, distance, and inclination) are likewise consistent between the pre-cut and post-cut analyses at every cut.
The early data prefer slightly larger values, but with intervals that include the full-data value.
The eccentricity thus passes a time-domain consistency test, as expected for an eccentric source and not in general for an effect that mimics eccentricity only in the full signal~\cite{Bhat:2025lri}.
The reconstructions make this concrete (Fig.~\ref{fig:td_both} in Appendix~\ref{app:td}): once a segment constrains $e$, the signal reconstructed from it extends into the data it did not analyze and follows the full-data reconstruction there, cycle by cycle.

\emph{The eccentricity does not rely on the LLO data around the glitch.}
The glitch removed by NLSUB is not a single short burst: it extends over the last $\simeq 0.25$\,s of the inspiral in LLO, with an amplitude comparable to that of the early inspiral cycles of the signal, whereas after merger, where the signal is loudest, it is significantly weaker than the signal (top panels of Fig.~\ref{fig:td}).
The glitch removed by \texttt{gwsubtract} is qualitatively similar, and the louder one reconstructed by \texttt{BayesWave} with a QC signal model is also concentrated before the merger (insets of Fig.~\ref{fig:scalogram}).
No pre-cut analysis therefore fully excludes the glitch identified with auxiliary channels, whereas the post-cut analyses at $t_{\rm cut} = 0$ effectively do.
With the cut in LLO only, the analyses give $e \simeq 0.23$--$0.25$ at every cut, consistent with the full data, and the pre-cut and post-cut posteriors are nearly identical (Figs.~\ref{fig:td} and~\ref{fig:td_L1}).
This stability is not guaranteed by the shared LHO data: for GW191109\_010717, restricting the LLO data alone was enough to remove the preference for a negative effective spin~\cite{Udall:2024ovp}.
For GW200129, the full LHO data together with only the LLO data after merger give $e = 0.23^{+0.09}_{-0.13}$, almost as well measured as with all the data.
The same holds with only the LLO data before $-0.2$\,s, which also exclude most of the louder glitch reconstructed by \texttt{BayesWave} (Fig.~\ref{fig:scalogram}): $e = 0.24^{+0.08}_{-0.10}$.
Both are more informative than the LHO data alone (green violin in Fig.~\ref{fig:td}), which give $e = 0.16^{+0.14}_{-0.14}$; their maximum likelihood is at an eccentricity similar to the full-data value, but they cannot rule out lower values.

Both LLO segments help by breaking a degeneracy between $e$ and the chirp mass.
With the LHO data alone, $e$ is anticorrelated with the detector-frame chirp mass, from $\mathcal{M} \simeq 32\,M_\odot$ for $e < 0.1$ to $\simeq 29.5\,M_\odot$ for $e > 0.3$.
Adding the LLO data after merger fixes the chirp mass, and hence $e$, consistent with these data constraining the remnant, and hence the masses and spins.
Adding the LLO data before $-0.2$\,s, although they carry an SNR of only $\simeq 3$, similarly disfavors $\mathcal{M} \gtrsim 32\,M_\odot$, consistent with these data containing the early inspiral, where the chirp mass is best measured.
The eccentricity measurement therefore does not rely on the LLO data before merger, which contain the glitch.

\section{Joint signal-and-glitch inference of GW200129}
\label{sec:joint}

\begin{table*}[t]
\caption{Joint signal-and-glitch analyses using the unmitigated LLO data and, for comparison, the signal-only analyses using the unmitigated, \texttt{gwsubtract}, and NLSUB data of Ref.~\cite{Gamboa:2026ybr}.
We list the posterior probability of at least one glitch wavelet, $P(n \geq 1)$; the SNR of the loudest wavelet when $n \geq 1$, $\rho_0$, the eccentricity at 10\,Hz, $e$, the effective precessing spin, $\chi_{\rm p}$, and the detector-frame chirp mass, $\mathcal{M}$ (median and 90\% credible interval); and the Bayes factors of the eccentric analyses against the two QC + precessing analyses of the same data, with each evidence marginalized over the number of glitch wavelets.
The errors on $\log_{10}\mathcal{B}$ combine in quadrature, for each analysis, half the difference between the evidences of its two independent sampler runs, or the nested-sampling estimate if larger.
}
\label{tab:joint}
\small
\renewcommand{\arraystretch}{1.15}
\begin{ruledtabular}
\begin{tabular}{llccccccc}
& & & & & & & \multicolumn{2}{c}{$\log_{10}\mathcal{B}$ against QC + precessing} \\
\cline{8-9}
Signal model & $e$ prior & $P(n\geq1)$ & $\rho_0$ & $e$ & $\chi_{\rm p}$ & $\mathcal{M}\,[M_\odot]$ & \texttt{SEOBNRv6EPHM}, $e = 0$ & \texttt{NRSur7dq4} \\
\hline
\multicolumn{9}{l}{\emph{Unmitigated data, joint signal-and-glitch inference}} \\
eccentric + precessing (\texttt{SEOBNRv6EPHM}) & uniform & 0.09 & $2.4^{+2.5}_{-2.1}$ & $0.29^{+0.05}_{-0.05}$ & $0.32^{+0.30}_{-0.21}$ & $29.5^{+1.1}_{-1.0}$ & $4.4 \pm 0.2$ & $4.5 \pm 0.3$ \\
eccentric + precessing (\texttt{SEOBNRv6EPHM}) & log-uniform & 0.06 & $1.8^{+2.3}_{-1.6}$ & $0.28^{+0.05}_{-0.06}$ & $0.33^{+0.32}_{-0.21}$ & $29.6^{+1.1}_{-1.0}$ & $3.7 \pm 0.2$ & $3.8 \pm 0.3$ \\
eccentric, aligned spins (\texttt{SEOBNRv6EHM}) & uniform & 0.14 & $2.6^{+2.4}_{-2.3}$ & $0.29^{+0.05}_{-0.06}$ & -- & $29.6^{+1.1}_{-1.0}$ & $3.9 \pm 0.2$ & $4.0 \pm 0.3$ \\
eccentric, aligned spins (\texttt{SEOBNRv6EHM}) & log-uniform & 0.17 & $2.6^{+2.4}_{-2.3}$ & $0.29^{+0.05}_{-0.07}$ & -- & $29.7^{+1.1}_{-1.0}$ & $3.2 \pm 0.2$ & $3.3 \pm 0.3$ \\
QC + precessing (\texttt{SEOBNRv6EPHM}, $e = 0$) & -- & 0.96 & $5.3^{+2.1}_{-2.1}$ & -- & $0.55^{+0.32}_{-0.29}$ & $33.0^{+1.2}_{-1.8}$ & -- & -- \\
QC + precessing (\texttt{NRSur7dq4}) & -- & 0.83 & $4.7^{+2.3}_{-2.3}$ & -- & $0.72^{+0.23}_{-0.41}$ & $31.9^{+1.9}_{-3.5}$ & -- & -- \\
\hline
\multicolumn{9}{l}{\emph{Unmitigated data, signal only~\cite{Gamboa:2026ybr}}} \\
eccentric + precessing (\texttt{SEOBNRv6EPHM}) & uniform & -- & -- & $0.29^{+0.06}_{-0.06}$ & $0.32^{+0.30}_{-0.21}$ & $29.5^{+1.1}_{-1.2}$ & $5.7 \pm 0.1$ & $5.4 \pm 0.1$ \\
eccentric + precessing (\texttt{SEOBNRv6EPHM}) & log-uniform & -- & -- & $0.28^{+0.04}_{-0.05}$ & $0.33^{+0.35}_{-0.21}$ & $29.7^{+1.1}_{-1.0}$ & $4.8 \pm 0.1$ & $4.6 \pm 0.1$ \\
\hline
\multicolumn{9}{l}{\emph{\texttt{gwsubtract} data, signal only~\cite{Gamboa:2026ybr}}} \\
eccentric + precessing (\texttt{SEOBNRv6EPHM}) & uniform & -- & -- & $0.26^{+0.05}_{-0.07}$ & $0.27^{+0.31}_{-0.19}$ & $29.9^{+1.1}_{-1.0}$ & $4.6 \pm 0.1$ & $4.4 \pm 0.1$ \\
eccentric + precessing (\texttt{SEOBNRv6EPHM}) & log-uniform & -- & -- & $0.25^{+0.04}_{-0.07}$ & $0.29^{+0.32}_{-0.21}$ & $30.0^{+1.2}_{-1.0}$ & $3.9 \pm 0.1$ & $3.6 \pm 0.1$ \\
\hline
\multicolumn{9}{l}{\emph{NLSUB data, signal only~\cite{Gamboa:2026ybr}}} \\
eccentric + precessing (\texttt{SEOBNRv6EPHM}) & uniform & -- & -- & $0.24^{+0.05}_{-0.07}$ & $0.27^{+0.29}_{-0.19}$ & $30.2^{+1.1}_{-1.0}$ & $3.6 \pm 0.1$ & $3.5 \pm 0.1$ \\
eccentric + precessing (\texttt{SEOBNRv6EPHM}) & log-uniform & -- & -- & $0.23^{+0.06}_{-0.07}$ & $0.26^{+0.28}_{-0.18}$ & $30.2^{+1.2}_{-1.0}$ & $3.0 \pm 0.1$ & $2.9 \pm 0.1$ \\
\end{tabular}
\end{ruledtabular}

\end{table*}

\begin{figure}[t]
\includegraphics[width=\columnwidth]{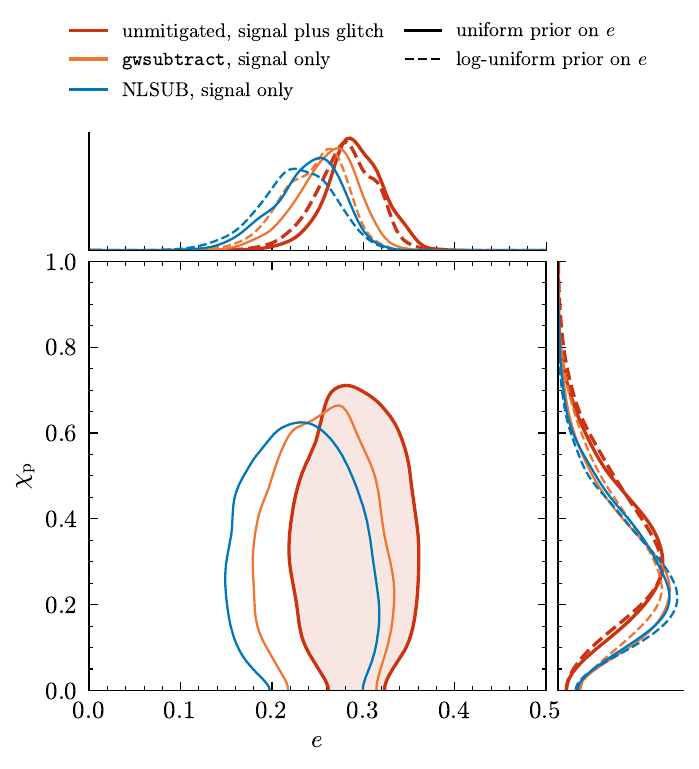}
\caption{Eccentricity at 10\,Hz and effective precessing spin from the eccentric + precessing (\texttt{SEOBNRv6EPHM}) analyses with the three treatments of the glitch: the joint signal-and-glitch analysis of the unmitigated data (red), and the signal-only analyses of the \texttt{gwsubtract} (orange) and NLSUB (blue) data of Ref.~\cite{Gamboa:2026ybr}.
Main panel: 90\% credible regions for a uniform prior on $e$.
Side panels: marginal distributions for a uniform (solid) and a log-uniform (dashed) prior on $e$.}
\label{fig:ecc_chip}
\end{figure}

\begin{figure}[t]
\includegraphics[width=\columnwidth]{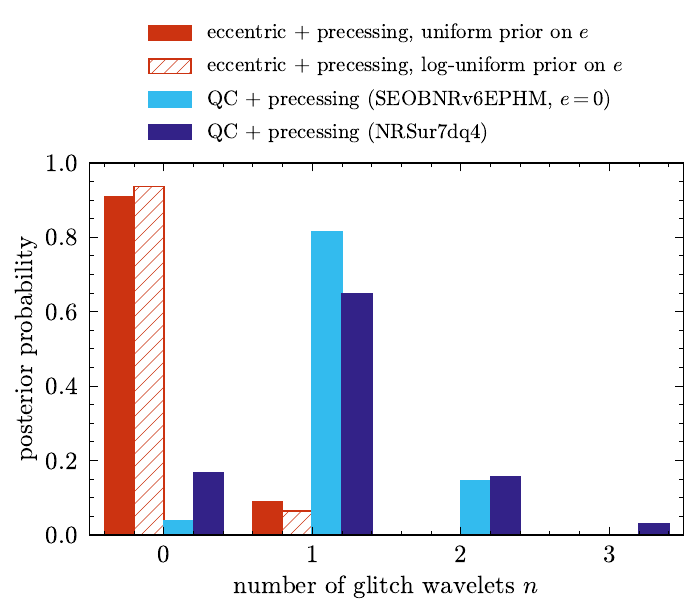}
\caption{Posterior probability of the number of glitch wavelets in LLO, $n$, in the joint signal-and-glitch analyses of the unmitigated data: eccentric + precessing (\texttt{SEOBNRv6EPHM}) with a uniform (filled) and a log-uniform (hatched) prior on $e$, and the two QC + precessing analyses.}
\label{fig:pn}
\end{figure}

\begin{figure}[t]
\includegraphics[width=\columnwidth]{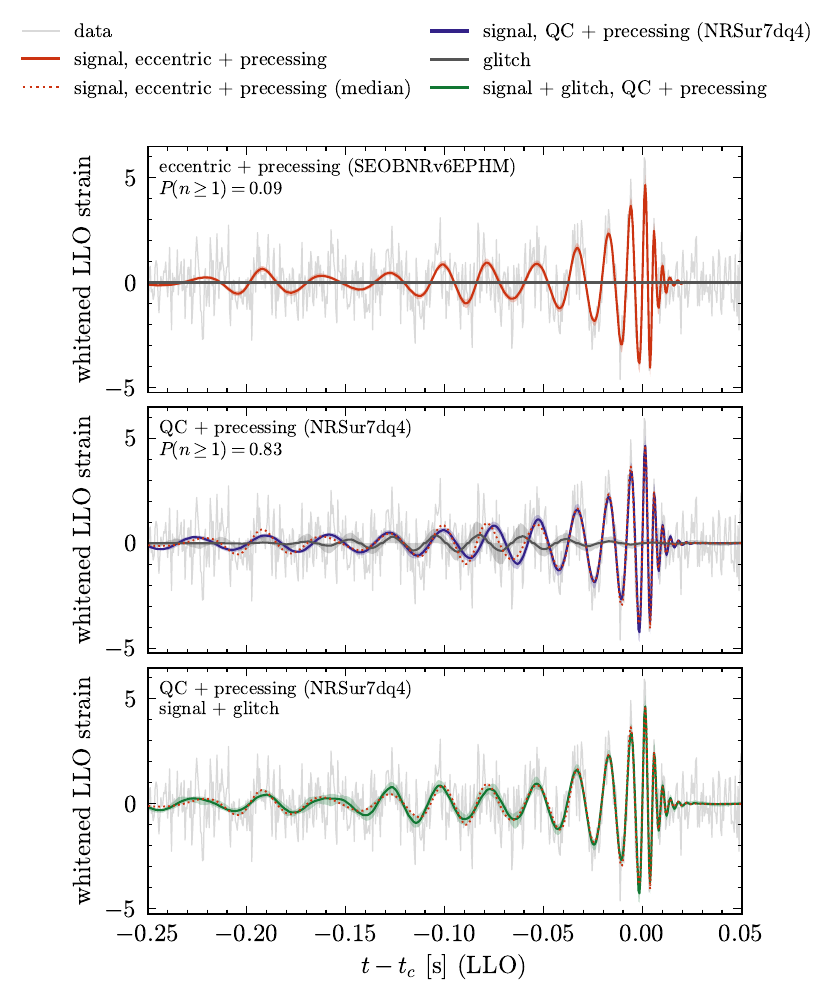}
\caption{Whitened LLO data (light gray) around the merger, with the signal and the glitch (dark gray) reconstructed by the joint signal-and-glitch analyses eccentric + precessing (\texttt{SEOBNRv6EPHM}, top, red) and QC + precessing (\texttt{NRSur7dq4}, middle, indigo): median and 90\% credible interval.
The bottom panel shows the sum of the signal and the glitch of the QC + precessing analysis, computed for each posterior sample (green); the dotted red line in the two lower panels is the median signal of the eccentric + precessing analysis.
The panel labels give the posterior probability of at least one wavelet.
Times are measured from the merger time $t_c$ in LLO.}
\label{fig:recon}
\end{figure}

\begin{figure}[t]
\includegraphics[width=\columnwidth]{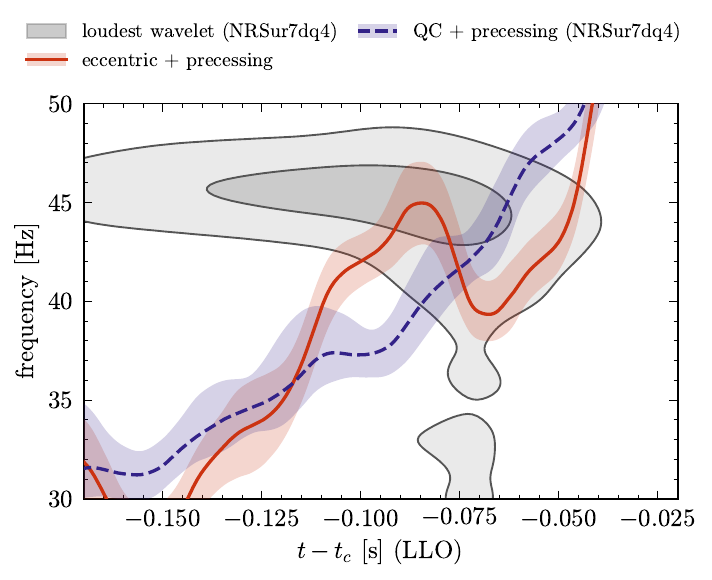}
\caption{Central time and frequency of the loudest glitch wavelet in the joint analysis QC + precessing (\texttt{NRSur7dq4}), for posterior samples with $n \geq 1$: 50\% and 90\% highest-density regions (gray).
The lines and bands are the median and 90\% credible interval of the instantaneous frequency of the whitened LLO signal in the analyses eccentric + precessing (\texttt{SEOBNRv6EPHM}, red) and QC + precessing (\texttt{NRSur7dq4}, dashed indigo).
The frequency of the eccentric signal rises at each periastron passage; the wavelet lies at the last one, near 45\,Hz, where the eccentric and QC signals differ most.
Times are measured from the merger time $t_c$ in LLO.}
\label{fig:wavelet_tf}
\end{figure}

We now analyze the unmitigated data with the joint signal-and-glitch model of Sec.~\ref{sec:joint_methods}.
Since every signal model can then fit a glitch, comparing them tests the alternative that the feature attributed to eccentricity is instead a QC signal plus a glitch, which a comparison of signal-only analyses does not.
Table~\ref{tab:joint} summarizes the joint analyses, together with the signal-only analyses of Ref.~\cite{Gamboa:2026ybr} for comparison.

\emph{Eccentricity is strongly preferred even when every model can fit a glitch.}
The eccentric + precessing (\texttt{SEOBNRv6EPHM}) analysis is preferred over the two QC + precessing analyses by $\log_{10}\mathcal{B} \simeq 4.4$--$4.5$ with a uniform prior on eccentricity, and by $3.7$--$3.8$ with a log-uniform prior (Table~\ref{tab:joint}).
The eccentricity is well measured and away from zero, $e = 0.29^{+0.05}_{-0.05}$ (median and 90\% credible interval).
It is nearly the same with the log-uniform prior (Fig.~\ref{fig:ecc_chip}) and for eccentric, aligned spins (\texttt{SEOBNRv6EHM}; Table~\ref{tab:joint}), even though these analyses are free to attribute any unmodeled power to the glitch.

\emph{The eccentric models give no significant evidence for precession.}
Eccentric + precessing (\texttt{SEOBNRv6EPHM}) is preferred over eccentric, aligned spins (\texttt{SEOBNRv6EHM}) by $\log_{10}\mathcal{B} = 0.5$ with both priors on eccentricity.
Compared with the eccentric analysis, the QC analyses recover larger precessing spins, $\chi_{\rm p} \simeq 0.55$--$0.72$ compared with $0.32$, and larger chirp masses, $\mathcal{M} \simeq 32$--$33\,M_\odot$ compared with $29.5\,M_\odot$ (Table~\ref{tab:joint}).
They also recover more equal masses and larger effective spins.
\texttt{SEOBNRv6EPHM} omits the asymmetry between the $(\ell, m)$ and $(\ell, -m)$ multipoles that in-plane spins produce in the coprecessing frame, which can affect the measurement of precession in GW200129 when it is analyzed with QC models~\cite{Kolitsidou:2024vub,Estelles:2025zah}.
These mode asymmetries matter mostly near merger, whereas the eccentricity is measured mostly from the last $\simeq 0.2$\,s of the inspiral (Sec.~\ref{sec:td}), so omitting them is not expected to produce a spurious eccentricity: consistently, a QC signal with nearly maximal in-plane spins, and hence large asymmetries, is recovered without eccentricity (Sec.~\ref{sec:inj_joint}).
Including them is also not expected to lower the evidence for eccentricity: they are small at the moderate precessing spins favored by the eccentric analysis, so they would leave its likelihood nearly unchanged there and could at most raise it at more strongly precessing configurations, whereas \texttt{NRSur7dq4} already includes them.

\emph{Modeling the glitch and subtracting it give consistent results.}
The signal-only analyses of the \texttt{gwsubtract} and NLSUB data, in which the glitch is subtracted using auxiliary channels before the analysis, prefer the eccentric + precessing model over the two QC + precessing models by $\log_{10}\mathcal{B} \simeq 4.4$--$4.6$ (\texttt{gwsubtract}) and $3.5$--$3.6$ (NLSUB) with a uniform prior on eccentricity~\cite{Gamboa:2026ybr}, comparable to the joint analyses (Table~\ref{tab:joint}).
The eccentricity from the joint analyses is slightly larger than from the mitigated data, $e = 0.26^{+0.05}_{-0.07}$ (\texttt{gwsubtract}) and $0.24^{+0.05}_{-0.07}$ (NLSUB), but consistent with both.
The chirp mass and $\chi_{\rm p}$ also agree within their uncertainties (Fig.~\ref{fig:ecc_chip} and Table~\ref{tab:joint}).
The signal-only analysis of the unmitigated data, which ignores the glitch, gives $\log_{10}\mathcal{B} \simeq 5.4$--$5.7$ and the same eccentricity, $e = 0.29^{+0.06}_{-0.06}$ (Table~\ref{tab:joint}).
Modeling the glitch therefore lowers the Bayes factors by $\simeq 0.8$--$1.3$.
Part of this drop is an Occam penalty for the eccentric models, which do not need a glitch; the rest comes from the QC models, which improve their fit by attributing to a glitch part of the signal they cannot reproduce (Sec.~\ref{sec:injections}).
The joint analysis is therefore the more conservative test of the eccentric interpretation: it lowers the Bayes factors, but leaves the eccentricity unchanged.
The evidence for eccentricity is substantially weaker only when the glitch reconstructions subtracted from the data assume a QC signal, as for the \texttt{BayesWave} reconstructions from Ref.~\cite{Payne:2022spz} discussed in Sec.~\ref{sec:intro}.

\emph{The QC models require a glitch; the eccentric models do not} (Fig.~\ref{fig:pn}).
Both QC + precessing analyses place at least one wavelet, with $P(n \geq 1) = 0.96$ (\texttt{SEOBNRv6EPHM}, $e = 0$) and $0.83$ (\texttt{NRSur7dq4}), and $\rho_0 \simeq 5$.
The joint analyses with \texttt{NRSur7dq4} of Ref.~\cite{Cheung:2026myt} similarly prefer one wavelet.
For the eccentric analyses, $P(n \geq 1) = 0.06$--$0.17$, with $\rho_0 \simeq 2$--$3$.
When the eccentric + precessing analyses do place a wavelet, it is often in a separate cluster shortly after merger, unrelated to the chirp.
Figure~\ref{fig:recon} shows the glitch in the time domain.
For QC + precessing (\texttt{NRSur7dq4}), the glitch reconstruction is an oscillation lasting a few cycles over the $\simeq 0.15$\,s before merger, which adds to the inspiral of the signal model.
For eccentric + precessing (\texttt{SEOBNRv6EPHM}), the median glitch reconstruction is consistent with zero.
The signal of the QC + precessing analysis departs from that of the eccentric + precessing analysis in the cycles before merger, where the glitch is placed, whereas the sum of the QC signal and the glitch follows the eccentric signal closely.
The glitch of the QC + precessing analyses resembles the \texttt{BayesWave} reconstructions of Ref.~\cite{Payne:2022spz}, also obtained with a QC signal model, more closely than the glitch identified with auxiliary channels.
In LLO at 25--60\,Hz, its median overlap (i.e., the normalized noise-weighted inner product) is 0.7--0.9 with the three fair draws, and $\simeq 0.5$ with the \texttt{gwsubtract} and NLSUB estimates.
The comparison of the signal models does not depend on which of these estimates is closer to the true glitch: the QC models are free to fit a glitch like the \texttt{BayesWave} reconstructions, and do so, but are still disfavored by $\log_{10}\mathcal{B} \simeq 4.4$--$4.5$.

\emph{The glitch found by the QC models sits at the last resolved periastron passage of the eccentric signal.}
The loudest wavelet of the QC + precessing (\texttt{NRSur7dq4}) analysis concentrates at $\simeq 45$\,Hz and $\simeq 0.06$--$0.15$\,s before merger (Fig.~\ref{fig:wavelet_tf}).
This is the last resolved periastron passage of the eccentric signal, i.e., the last one that produces a distinct oscillation of the frequency before the plunge: the frequency rises at periastron and falls again before the next one, which a QC signal, whose frequency increases monotonically, cannot follow.
In LLO, the excess power at this time and frequency (Fig.~\ref{fig:scalogram}) is still present after the \texttt{gwsubtract} and NLSUB mitigations, which remove only a weak glitch there (insets of Fig.~\ref{fig:scalogram}): it is consistent with the eccentric signal itself.
Similarly, Ref.~\cite{Payne:2022spz} found no strong evidence for a glitch overlapping the signal in LLO when describing the signal with coherent wavelets instead of a QC model, although this analysis is less sensitive to glitches than one with a signal model.

\begin{figure}
\includegraphics[width=\columnwidth]{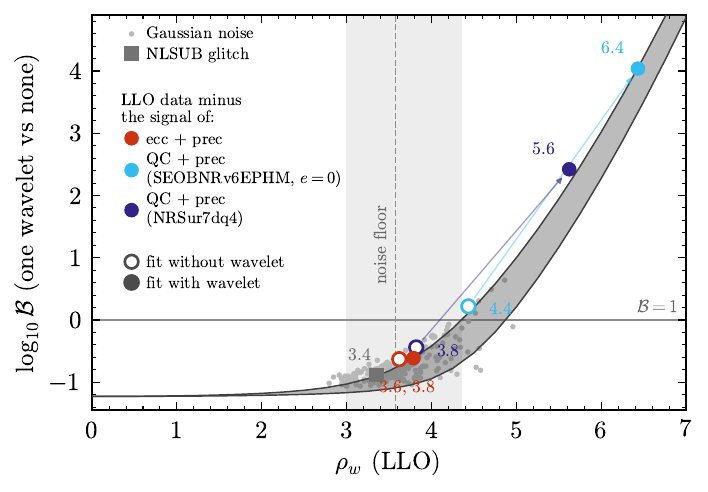}
\caption{Bayes factor of one wavelet against none for a fixed LLO residual, against $\rho_w$, the largest SNR that a single wavelet of the prior can capture from it.
Dark band: single wavelets of known SNR in zero noise, for central frequencies of 30--45\,Hz and quality factors of 3--20.
Dots: 200 realizations of Gaussian noise with no wavelet; light band and dashed line: 90\% range and median of their $\rho_w$ (the noise floor).
Markers, labeled with their $\rho_w$: the glitch estimated by NLSUB, and the LLO data minus the maximum-likelihood signal of the eccentric + precessing analysis and of the QC + precessing analyses with \texttt{SEOBNRv6EPHM} ($e = 0$) and \texttt{NRSur7dq4}, from the posterior samples with $n = 0$ (open, signal fitted without a wavelet) and $n \geq 1$ (filled, fitted together with the wavelets), joined by arrows.
A wavelet is favored ($\mathcal{B} > 1$) only for $\rho_w \gtrsim 4.5$: the eccentric + precessing residual stays below this threshold in both cases, whereas the QC + precessing residuals cross it only when the signal is fitted together with the wavelets.}
\label{fig:occam}
\end{figure}

That the eccentric analyses prefer $n = 0$ does not contradict the glitch identified with auxiliary channels by \texttt{gwsubtract} and NLSUB.
In the transdimensional model, a wavelet is included only if it increases the evidence.
The gain in likelihood from fitting excess power, $\simeq \rho^2/2$ for a wavelet with SNR $\rho$, must outweigh the Occam penalty from the prior volume of the wavelet parameters (central time and frequency, quality factor, phase, and SNR), only a small fraction of which fits the data.
What matters is therefore not the total SNR of a feature but the SNR that a single wavelet of the prior can capture from a residual $r$ in LLO,
\begin{equation}
\rho_w = \max_w \frac{\langle r \,|\, w \rangle}{\sqrt{\langle w \,|\, w \rangle}},
\label{eq:rhow}
\end{equation}
i.e., the matched-filter SNR of one wavelet $w$, maximized over the wavelet prior.
For an analysis, we take $r = d - \hat h$, the data after subtracting the maximum-likelihood signal $\hat h$; we also evaluate $\rho_w$ for an estimate of the glitch alone and for pure noise.
Over 200 realizations of Gaussian noise drawn from the LLO analysis PSD, with no signal, $\rho_w \simeq 3.6$ (median; 3.0--4.4 at 90\%): this is the noise floor of the wavelet model.
Running the wavelet model alone, with no signal model, on such noise realizations gives $P(n \geq 1) \simeq 0.1$--$0.2$.
To find how loud a feature must be to be fitted, we compute the Bayes factor of one wavelet against none for a fixed residual in LLO, integrating the likelihood ratio over the wavelet prior with the signal parameters held fixed.
We evaluate it for single wavelets of known SNR, with different central frequencies and quality factors, in zero noise, and for the noise realizations above, with no wavelet.
In both cases the Bayes factor depends on the residual mainly through $\rho_w$, along nearly the same curve (Fig.~\ref{fig:occam}): it is $\simeq 0.15$ at the noise floor, and it exceeds unity only for $\rho_w \gtrsim 4.5$ (4.3--4.9, depending on the central frequency and quality factor of the wavelet).
A feature is therefore fitted only when its $\rho_w$ is clearly above the noise floor.
As for any Bayes factor, these values depend on the prior and hold for the wavelet prior used here: a narrower prior lowers the threshold, so that quieter features are fitted.

The glitch estimated by NLSUB, the difference between the unmitigated and the NLSUB data, has a total SNR of $\simeq 14$ in LLO, but it is spread over the whole premerger window (Fig.~\ref{fig:td}).
A single wavelet therefore captures only $\rho_w \simeq 3.4$ of it, at the level of the noise floor.
Such a glitch, or a quieter or more extended one, is treated as part of the noise, and the posterior favors $n = 0$ even though a glitch is present.
This is consistent with Refs.~\cite{Hourihane:2022doe, Udall:2025bts}, which found that glitches of SNR $\lesssim 5$ are likely to go undetected and are only partially captured by a wavelet model.
This is the case for the eccentric analyses, whose $P(n \geq 1)$ is at the level found in pure noise.

\emph{The QC models fit a different signal when a wavelet is available.}
For each analysis, we compute $\rho_w$ for two residuals (Fig.~\ref{fig:occam}).
The first is the data minus the maximum-likelihood signal among the posterior samples with $n = 0$, i.e., the signal fitted without a wavelet, as if a wavelet were added to the residual afterward (sequentially).
The second is the data minus the maximum-likelihood signal among the samples with $n \geq 1$, i.e., the signal fitted together with the wavelets.
The two differ when handing a feature to a wavelet lets the signal fit the rest of the data differently.
For the eccentric + precessing analysis they do not: the fit is nearly the same with or without a wavelet, and both residuals are at the noise floor.
For the QC + precessing analyses, instead, they do.
Without a wavelet, the residual is near or below the threshold, with $\rho_w \simeq 4.4$ (\texttt{SEOBNRv6EPHM}, $e = 0$) and $3.8$ (\texttt{NRSur7dq4}).
With the wavelets, the QC signal moves to a different solution, with a maximum-likelihood chirp mass of $\simeq 33\,M_\odot$ instead of $\simeq 28$--$30.5\,M_\odot$, and leaves a residual well above the threshold, with $\rho_w \simeq 6.4$ and $5.6$, respectively.
The QC models thus admit two solutions, and the evidence favors the one in which the wavelet takes the feature that the signal cannot reproduce.
These estimates are only approximate, because they hold the signal fixed at a maximum-likelihood fit and consider a single wavelet in LLO, whereas the joint analyses fit the signal and the wavelets together.
We therefore test this interpretation with joint analyses of synthetic signals in Sec.~\ref{sec:inj_joint}, and explain it in Sec.~\ref{sec:linear}.

\section{Analyses of synthetic signals}

\label{sec:injections}

\subsection{Joint signal-and-glitch analyses}
\label{sec:inj_joint}

\begin{table*}[t]
\caption{Joint signal-and-glitch analyses of the zero-noise injections of Sec.~\ref{sec:inj_joint} and, for comparison, of GW200129 (Table~\ref{tab:joint}).
For each injection, the first row gives the injected values.
The columns are as in Table~\ref{tab:joint}, and $\log_{10}\mathcal{B}$ is the Bayes factor of the eccentric + precessing against the QC + precessing (\texttt{NRSur7dq4}) analysis of the same data.}
\label{tab:inj}
\renewcommand{\arraystretch}{1.15}
\begin{ruledtabular}
\begin{tabular}{lcccccc}
Signal model & $P(n\geq1)$ & $\rho_0$ & $e$ & $\chi_{\rm p}$ & $\mathcal{M}\,[M_\odot]$ & $\log_{10}\mathcal{B}$ \\
\hline
\multicolumn{7}{l}{\emph{Eccentric signal}} \\
injected & -- & -- & $0.28$ & $0.56$ & $30.3$ & -- \\
eccentric + precessing (\texttt{SEOBNRv6EPHM}) & 0.02 & $0.7^{+1.3}_{-0.6}$ & $0.26^{+0.04}_{-0.07}$ & $0.34^{+0.36}_{-0.25}$ & $30.5^{+1.2}_{-1.0}$ & $4.7 \pm 0.1$ \\
QC + precessing (\texttt{NRSur7dq4}) & 0.06 & $0.9^{+1.6}_{-0.8}$ & -- & $0.48^{+0.37}_{-0.33}$ & $31.6^{+1.6}_{-1.6}$ & -- \\
\hline
\multicolumn{7}{l}{\emph{QC signal and glitch}} \\
injected & -- & -- & $0$ & $0.91$ & $30.2$ & -- \\
eccentric + precessing (\texttt{SEOBNRv6EPHM}) & 0.12 & $1.8^{+2.7}_{-1.6}$ & $0.06^{+0.09}_{-0.05}$ & $0.50^{+0.36}_{-0.35}$ & $31.7^{+1.9}_{-1.7}$ & $-1.3 \pm 0.1$ \\
QC + precessing (\texttt{NRSur7dq4}) & 0.10 & $1.5^{+2.5}_{-1.4}$ & -- & $0.72^{+0.23}_{-0.43}$ & $31.2^{+2.0}_{-2.1}$ & -- \\
\hline
\multicolumn{7}{l}{\emph{Eccentric signal and glitch}} \\
injected & -- & -- & $0.28$ & $0.56$ & $30.3$ & -- \\
eccentric + precessing (\texttt{SEOBNRv6EPHM}) & 0.07 & $1.5^{+2.5}_{-1.4}$ & $0.29^{+0.04}_{-0.05}$ & $0.43^{+0.34}_{-0.28}$ & $30.0^{+1.1}_{-0.9}$ & $5.4 \pm 0.1$ \\
QC + precessing (\texttt{NRSur7dq4}) & 0.86 & $5.2^{+2.1}_{-2.3}$ & -- & $0.60^{+0.32}_{-0.39}$ & $32.5^{+1.9}_{-1.9}$ & -- \\
\hline
\multicolumn{7}{l}{\emph{GW200129, unmitigated data (Table~\ref{tab:joint})}} \\
eccentric + precessing (\texttt{SEOBNRv6EPHM}) & 0.09 & $2.4^{+2.5}_{-2.1}$ & $0.29^{+0.05}_{-0.05}$ & $0.32^{+0.30}_{-0.21}$ & $29.5^{+1.1}_{-1.0}$ & $4.5 \pm 0.3$ \\
QC + precessing (\texttt{NRSur7dq4}) & 0.83 & $4.7^{+2.3}_{-2.3}$ & -- & $0.72^{+0.23}_{-0.41}$ & $31.9^{+1.9}_{-3.5}$ & -- \\
\end{tabular}
\end{ruledtabular}

\end{table*}

\begin{figure}[t]
\includegraphics[width=\columnwidth]{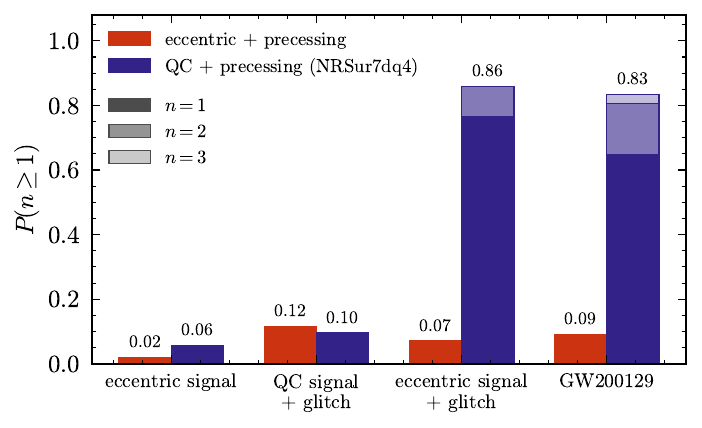}
\caption{Posterior probability of at least one glitch wavelet in LLO, $P(n \geq 1)$, in the joint analyses eccentric + precessing (\texttt{SEOBNRv6EPHM}, red) and QC + precessing (\texttt{NRSur7dq4}, indigo) of the three zero-noise injections, in which the glitch is the NLSUB estimate of the glitch of GW200129, and of GW200129.
The shades give the contributions of $n = 1$, 2 and 3 wavelets.}
\label{fig:inj_pn}
\end{figure}

\begin{figure}[t]
\includegraphics[width=\columnwidth]{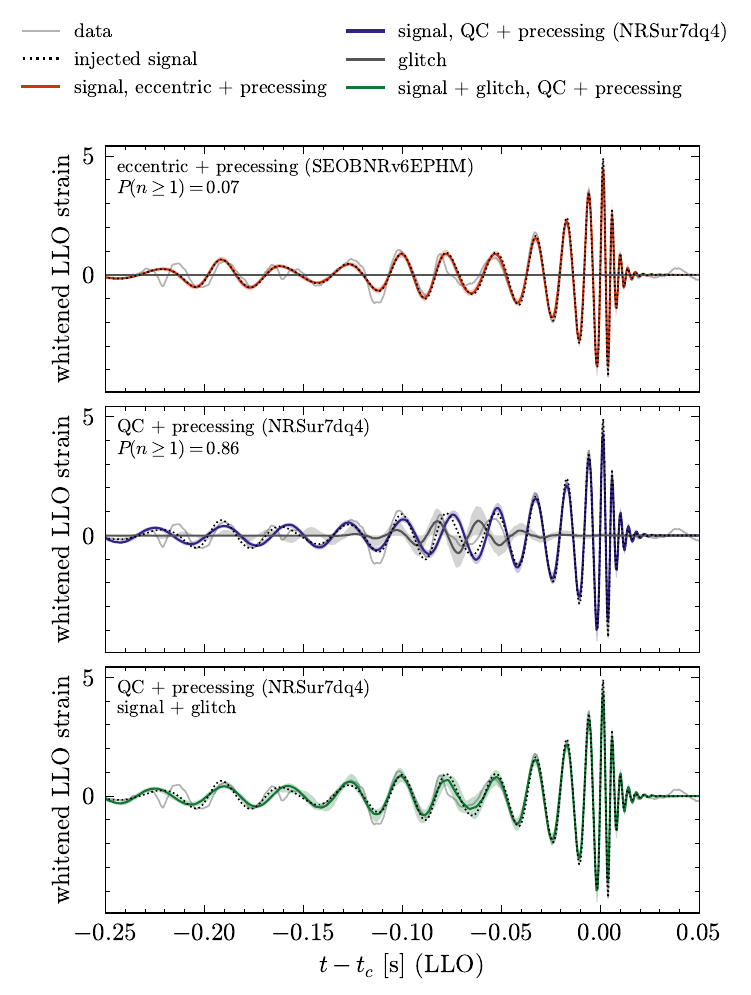}
\caption{As in Fig.~\ref{fig:recon}, but for the zero-noise injection with the eccentric signal and the glitch: data (gray), and signal and glitch (dark gray) reconstructed by the joint analyses eccentric + precessing (\texttt{SEOBNRv6EPHM}, top, red) and QC + precessing (\texttt{NRSur7dq4}, middle, indigo), with the injected signal (dotted black).
The bottom panel shows the sum of the signal and the glitch of the QC + precessing analysis, computed for each posterior sample (green).
Times are measured from the merger time $t_c$ of the injected signal in LLO.}
\label{fig:inj_recon}
\end{figure}

\begin{figure}[t]
\includegraphics[width=\columnwidth]{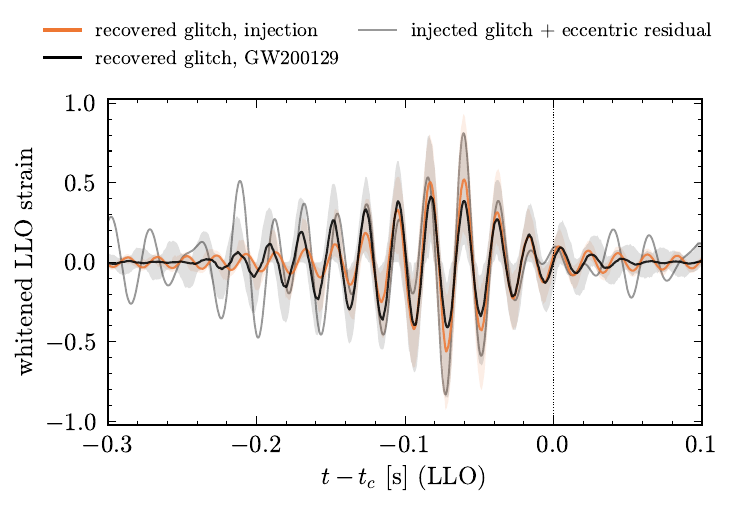}
\caption{Whitened LLO glitch reconstructed by the joint analysis QC + precessing (\texttt{NRSur7dq4}) of the injection with the eccentric signal and the glitch (orange) and of GW200129 (black): median and 90\% credible interval over posterior samples with $n \geq 1$.
The gray line is the injected glitch plus the eccentric residual, i.e., the injected eccentric signal minus the maximum-likelihood signal of the QC + precessing analysis.
All curves are restricted to 20--50\,Hz, the prior range of the central frequency of the wavelets.
Times are measured from the merger time $t_c$ in LLO.}
\label{fig:inj_glitch}
\end{figure}

To test whether a known signal and glitch reproduce the results of the joint analyses of GW200129 (Sec.~\ref{sec:joint}), we analyze three synthetic data sets in zero noise, with the PSDs of the GW200129 analyses.
The first contains an eccentric, spin-precessing signal, the maximum-likelihood sample of the signal-only eccentric + precessing (\texttt{SEOBNRv6EPHM}) analysis of the NLSUB data of Ref.~\cite{Gamboa:2026ybr}, with $e = 0.28$, $\chi_{\rm p} = 0.56$, $\mathcal{M} = 30.3\,M_\odot$, and SNRs of $\simeq 21$ in LLO and $\simeq 15$ in LHO.
The second contains a QC, spin-precessing signal, the maximum-likelihood sample of the signal-only QC + precessing (\texttt{NRSur7dq4}) analysis of the NLSUB data, with $\chi_{\rm p} = 0.91$ and $\mathcal{M} = 30.2\,M_\odot$, to which we add, in LLO, the NLSUB estimate of the glitch, i.e., the difference between the unmitigated and NLSUB data.
The third contains the eccentric signal of the first and the same glitch.
We analyze each data set with the joint signal-and-glitch model of Sec.~\ref{sec:joint_methods}, with the eccentric + precessing (\texttt{SEOBNRv6EPHM}) and QC + precessing (\texttt{NRSur7dq4}) signal models and the same priors as for GW200129.
The third data set is GW200129 as the eccentric interpretation describes it, an eccentric signal plus the glitch estimated from auxiliary channels, while the first two are the alternatives, an eccentric signal without the glitch and a QC signal with it.
If the eccentric interpretation is correct, we expect the third data set to reproduce the joint analyses of GW200129; the first two test whether the eccentric signal or the glitch alone could do so as well.

Table~\ref{tab:inj} and Fig.~\ref{fig:inj_pn} show the results.
Neither the eccentric signal alone nor the QC signal with the glitch requires a wavelet in either analysis: on their own, neither the glitch nor the part of the eccentric signal that the QC model cannot reproduce is loud enough.
The eccentric signal with the glitch is instead recovered with a glitch by the QC + precessing analysis, with $P(n \geq 1) = 0.86$, and without one by the eccentric + precessing analysis, as found for GW200129.
The eccentric + precessing analysis reproduces the injected signal, whereas the signal of the QC + precessing analysis departs from it in the cycles before merger, where the glitch is placed, and only the sum of the two follows the data there (Fig.~\ref{fig:inj_recon}).
The glitch of the QC + precessing analysis is as loud as in GW200129 (Table~\ref{tab:inj}) and nearly identical in shape, with an overlap of 0.91 between the two median reconstructions (Fig.~\ref{fig:inj_glitch}).
As in GW200129, it sits at the last resolved periastron passage, close to where the frequency of the injected signal departs from that of the QC fit (Fig.~\ref{fig:wavelet_tf}).
To see where the SNR of the wavelet comes from, we project the wavelet $w$ of each posterior sample with $n \geq 1$ onto the injected glitch, $g$, and onto the rest of the residual, $d - g - h$, with $h$ the QC signal of the same sample.
This splits the matched-filter SNR of the wavelet in LLO, $\langle w | d - h\rangle/\sqrt{\langle w | w \rangle} \simeq 5.3$, into two parts.
The glitch contributes $\langle w | g\rangle/\sqrt{\langle w | w \rangle} \simeq 2.4$, less than the $\rho_w \simeq 3.4$ that a single wavelet can capture from the glitch alone.
The part of the eccentric signal left unexplained by the QC fit contributes $\simeq 2.9$.
Applying the same decomposition to the wavelets of the QC + precessing (\texttt{NRSur7dq4}) joint analysis of GW200129, with $g$ the NLSUB estimate of the glitch, gives a similar split: $\simeq 2.2$ from the glitch and $\simeq 2.7$ from the rest of the data out of $\simeq 4.9$.

The eccentricity is recovered whether or not the glitch is present, with $e = 0.26^{+0.04}_{-0.07}$ and $0.29^{+0.04}_{-0.05}$ for an injected value of 0.28, and the eccentric + precessing model is strongly preferred (Table~\ref{tab:inj}).
The glitch does not produce eccentricity: for the QC signal with the glitch, the posterior on $e$ peaks near zero, and $\log_{10}\mathcal{B} = -1.3$.
We also inject the same QC signal without the glitch: the eccentric + precessing analysis, here without a glitch model, again finds no eccentricity, $e = 0.04^{+0.07}_{-0.04}$, consistent with the value found with the glitch (Table~\ref{tab:inj}).
For the QC signal with the glitch, both analyses underestimate the injected $\chi_{\rm p} = 0.91$, which lies in the tail of the prior.
The eccentric + precessing analysis recovers a lower value than the QC + precessing analysis, likely because \texttt{SEOBNRv6EPHM}, unlike \texttt{NRSur7dq4}, omits the mode asymmetries induced by in-plane spins.
For the eccentric signal with the glitch, the eccentric + precessing analysis recovers the injected signal without significant bias.
The injected values of all parameters lie within the 90\% credible intervals, and the posteriors differ only slightly from those of the eccentric signal alone, well within their widths.
The glitch slightly raises $e$ and the Bayes factor, consistent with the slightly lower values found for GW200129 from the \texttt{gwsubtract} and NLSUB data than from the unmitigated data analyzed with a signal-only model (Table~\ref{tab:joint}).
Even the most conservative of these analyses, of the NLSUB data, favors eccentricity.
The QC + precessing analysis is instead biased even though it can fit the glitch.
With the glitch, its chirp mass moves to $\mathcal{M} = 32.5^{+1.9}_{-1.9}\,M_\odot$, from $\simeq 31.6\,M_\odot$ without it, within the range of the QC + precessing analyses of GW200129 ($\simeq 32$--$33\,M_\odot$).
Its 90\% credible interval excludes the injected value of $30.3\,M_\odot$.
For both analyses, the posteriors of this injection agree with those of GW200129 within their widths (Fig.~\ref{fig:inj_corner} in Appendix~\ref{app:inj}), with offsets consistent with the noise in the data of GW200129, which the injection does not contain.

\subsection{Why the QC models need a glitch}
\label{sec:linear}

In the injections of Sec.~\ref{sec:inj_joint}, the QC + precessing analysis needs a wavelet only when both the glitch and the part of the eccentric signal that the QC model cannot reproduce are present, and the two add at the last periastron passage.
The linear-signal approximation used to predict parameter biases from waveform errors~\cite{Cutler:2007mi} and from overlapping or inaccurately removed signals~\cite{Antonelli:2021vwg} accounts for the outcomes of Sec.~\ref{sec:inj_joint}, and shows to what extent one can predict, from the data after subtracting the best-fit signal, whether the joint analysis will find a wavelet.
Let the data contain a QC signal $h(\theta)$, Gaussian noise $\mathfrak{n}$, and a residual $\delta h$ that the QC family cannot represent: the eccentric modulation, the glitch, or both.
To linear order, the maximum-likelihood parameters are shifted by
\begin{equation}
\Delta\theta^i = (F^{-1})^{ij} \langle \partial_j h | \mathfrak{n} + \delta h \rangle, \qquad F_{ij} = \langle \partial_i h | \partial_j h \rangle.
\label{eq:bias}
\end{equation}
Here $\partial_i h = \partial h/\partial\theta^i$ and $F$ is the Fisher matrix.
The QC model absorbs the components of $\mathfrak{n}$ and $\delta h$ along the directions in which it can move, $\mathfrak{n}_\parallel + \delta h_\parallel \simeq \Delta\theta^i \partial_i h$, and leaves the orthogonal components in the residual, $r = \mathfrak{n}_\perp + \delta h_\perp$~\cite{Cutler:2007mi}.
A wavelet fitted to this residual, i.e., sequentially, is favored when its $\rho_w$, Eq.~\eqref{eq:rhow}, exceeds the threshold $\rho_w \simeq 4.5$ (Sec.~\ref{sec:joint}); the noise term alone gives the noise floor of Sec.~\ref{sec:joint}, and in zero noise $r = \delta h_\perp$.
We estimate these quantities in zero noise, from the injected signals and the maximum-likelihood QC fits of Sec.~\ref{sec:inj_joint}; as shown in Sec.~\ref{sec:joint}, the same threshold applies in zero noise.
For the eccentric modulation, $\delta h_\parallel$ shows up as the chirp-mass shift of the QC analysis of the injected eccentric signal, from the injected $30.3$ to $\simeq 31.6\,M_\odot$ (Table~\ref{tab:inj}).
Its orthogonal part $\delta h_\perp$, the injected eccentric signal minus its maximum-likelihood QC fit, has $\rho_w \simeq 2.4$.
The NLSUB glitch alone is spread over the whole premerger window and has $\rho_w \simeq 3.4$.
Neither is loud enough to require a wavelet on its own, as found in Sec.~\ref{sec:inj_joint}.

When both are present, their orthogonal parts add at the last periastron passage.
Sequentially, after subtracting the maximum-likelihood QC signal of the posterior samples with $n = 0$, one still finds only $\rho_w \simeq 4.5$, at the threshold.
The maximum-likelihood QC signal of the samples with $n \geq 1$, fitted together with the wavelets, instead leaves a residual with $\rho_w \simeq 5.9$, as for GW200129 (Sec.~\ref{sec:joint}).
The difference is the change of solution found there.
Without a wavelet, the best QC fit is a compromise between the periastron feature and the rest of the signal, with a maximum-likelihood chirp mass of $\simeq 31\,M_\odot$ for the injection.
With a wavelet taking the feature, it moves to $\simeq 33\,M_\odot$, the solution that fits the rest of the signal best, as in the QC analyses of GW200129 (Table~\ref{tab:joint}).
This is also why the part of the wavelet SNR that comes from the eccentric signal in Sec.~\ref{sec:inj_joint}, $\simeq 2.9$, exceeds the $\rho_w \simeq 2.4$ of the eccentric residual alone: it is measured against the QC solution found with the wavelet.
In the language of Ref.~\cite{Antonelli:2021vwg}, this is the difference between a local fit, in which components are fitted and subtracted in sequence, and a global fit, in which they are fitted together: $\rho_w$ computed sequentially underestimates how loud the joint analysis finds the wavelet.

Two conclusions follow for GW200129.
First, the wavelet of the QC analyses is consistent with the sum of the glitch and of the part of the eccentric signal that the QC model cannot reproduce, which is why it sits at the last periastron passage and why the eccentric analyses require none.
Second, the parameters of a QC analysis with a glitch model are those of the solution the QC model prefers once the periastron feature is handed to the wavelet: modeling the glitch does not remove the bias of an incomplete signal model, and it can hide the evidence for what is missing.
Reference~\cite{Hourihane:2022doe} found that a wavelet glitch model fitted jointly with an aligned-spin QC template does not absorb the power of missing higher modes or spin precession, which in their injections stays well below the threshold for adding a wavelet.
The same holds for precessing signals consistent with GW200129~\cite{Payne:2022spz}.
Reference~\cite{Hourihane:2022doe} also anticipated that louder unmodeled features could be absorbed.
GW200129 is such a case, in which the eccentric modulation adds to a real glitch at the same time and frequency.

\subsection{Background study in real noise}
\label{sec:background}

\begin{figure}[t]
\includegraphics[width=\columnwidth]{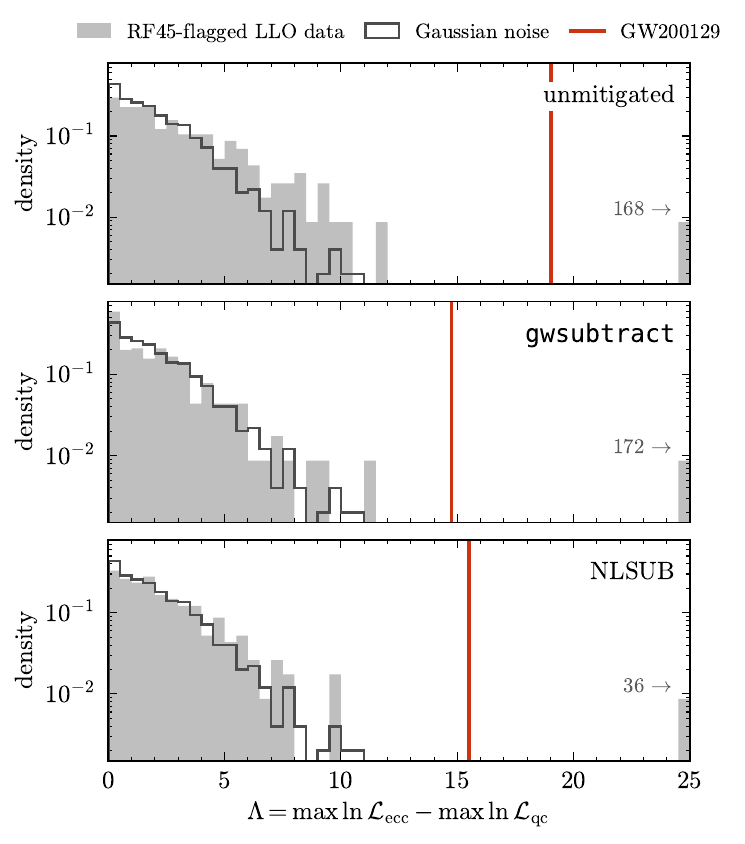}
\caption{Distribution of the test statistic $\Lambda = \max\ln\mathcal{L}_{\rm ecc} - \max\ln\mathcal{L}_{\rm qc}$ for QC signals injected into the unmitigated LLO data at times flagged by the RF45 auxiliary channel (gray) and into simulated Gaussian noise (black outline), with the QC signal taken from the analysis of the unmitigated (top), \texttt{gwsubtract} (middle) and NLSUB (bottom) data.
The vertical red line is the value for GW200129 in the corresponding data.
The single injection beyond the axis, marked with its value, is the only one that reaches the value of GW200129: its segment contains a glitch far louder than, and of a different class from, the one that overlaps GW200129.}
\label{fig:injection}
\end{figure}

Neither \texttt{gwsubtract} nor NLSUB removes the non-Gaussian noise from LLO completely: during glitch-active periods without a signal, $\sim 35\%$ ($\sim 25\%$) of the power at 30--50\,Hz after \texttt{gwsubtract} (NLSUB) is still non-Gaussian, compared with $\sim 60\%$ in the unmitigated data (Fig.~4 of Ref.~\cite{Macas:2023wiw}).
The analyses of Secs.~\ref{sec:td} and~\ref{sec:joint} test the glitch by removing the data around it or by modeling it; here we ask the complementary question of whether the glitch residual left by the mitigation, together with a QC signal, can produce the preference for eccentricity found for GW200129.
We answer it conservatively, by adding QC signals to unmitigated data containing glitches rather than to their residuals.

Unlike the injections of Sec.~\ref{sec:inj_joint}, which add the NLSUB estimate of the glitch that overlaps GW200129 and recover it with the joint signal-and-glitch model, this test uses the real population of glitches caused by the same fault and no glitch model.
We set up a frequentist test whose null hypothesis is that the data contain a QC signal plus the non-Gaussian noise caused by the electro-optic modulator fault, so that a small $p$-value rejects it.
The test statistic is $\Lambda = \max\ln\mathcal{L}_{\rm ecc} - \max\ln\mathcal{L}_{\rm qc}$, the difference between the maximum log-likelihoods of the eccentric + precessing (\texttt{SEOBNRv6EPHM}) model and of its QC limit (\texttt{SEOBNRv6EPHM}, $e = 0$).
This statistic is not the most powerful one, but it yields a valid frequentist test, at the cost of some sensitivity.\footnote{Bayes factors, such as those of Ref.~\cite{Gupte:2024jfe}, are not the most powerful statistic either, because the noise is non-Gaussian and the Gaussian likelihood is therefore misspecified.}

We construct the background from the $\simeq 4096$\,s of LLO data around GW200129 that are affected by the same electro-optic modulator fault.
Following Ref.~\cite{Macas:2023wiw}, we use the auxiliary channel \texttt{L1:LSC-POP\_A\_RF45\_I\_ERR\_DQ}, which records the fault directly and is insensitive to GWs.
We whiten the 4096\,s of this channel around the event by its own median noise spectrum and convert it to a $z$-score, $z = (x - \bar x)/\sigma_x$, with a single mean and standard deviation over the whole stretch.
Samples with $|z| > 6$, which Gaussian noise produces with probability $\sim 2 \times 10^{-9}$, mark glitches and give 366\,s of flagged data~\cite{Macas:2023wiw}.
We select 230 trigger times, at least 1\,s apart and more than 10\,s from GW200129, whose signal window ($-1$ to $+0.1$\,s around the trigger) lies entirely in flagged data.
At each of them we inject into the unmitigated LLO data the maximum-likelihood QC + precessing (\texttt{SEOBNRv6EPHM}, $e = 0$) waveform from the analysis of the unmitigated, \texttt{gwsubtract}, or NLSUB data, with simulated Gaussian noise in LHO.
For comparison, we also perform 1000 injections into simulated Gaussian noise in both detectors, with the same PSDs.

We maximize the likelihood with an identical procedure for every injection and for GW200129.
For the QC model we run differential evolution followed by a Nelder--Mead simplex over all parameters.
With eccentricity the likelihood is highly multimodal, because the anomaly is strongly correlated with the eccentricity and the chirp mass, so we seed the search with $10^4$ samples from a neural posterior estimator trained on \texttt{SEOBNRv5EHM}~\cite{Gamboa:2024hli} waveforms in noise from the third observing run~\cite{Dax:2021tsq, Gupte:2026whi}.
We rank them by the likelihood maximized over merger time and phase, and refine the best eight with Nelder--Mead.
Since the neural posterior estimator only provides starting points, its assumption of aligned spins does not restrict the final maximization.
For GW200129, the test statistic obtained in this way agrees to within $\simeq 1$ with the difference between the maximum log-likelihoods found by the nested-sampling analyses of Ref.~\cite{Gamboa:2026ybr}.
The $p$-value is $(k+1)/(N+1)$, where $k$ of the $N$ injections reach the test statistic of GW200129.

Figure~\ref{fig:injection} shows the result: a QC signal in this type of non-Gaussian noise reaches the test statistic of GW200129 in only one of the 230 flagged segments, the same one for each of the three QC signals.
This gives $p = 0.0087$, with the significance limited by the number of flagged segments.
The distribution in the flagged data is close to that in Gaussian noise: this noise adds little to the statistic beyond what Gaussian noise already produces, and is therefore unlikely to make a QC signal mimic an eccentric one.
The one segment that exceeds the test statistic of GW200129 contains a glitch far louder than the one that overlaps GW200129, of a different class and with a glitch SNR of $\sim 10^3$, which would be vetoed in a search.
We keep it because it passes the predefined selection: removing it after the fact would bias the $p$-value low.
This $p$-value is conservative: the glitches in the background are neither mitigated nor modeled, whereas the analyses of GW200129 either subtract the glitch with the auxiliary channels or model it jointly with the signal.

Like any background study, this test quantifies how often the alternatives included in the simulations, here a QC signal in the noise of the LLO fault, produce a preference for eccentricity.
It does not cover other effects that can be degenerate with eccentricity, such as gravitational lensing~\cite{Ezquiaga:2020gdt,Mishra:2025dpa}, a line-of-sight acceleration of the binary~\cite{Tiwari:2025aec,Pathak:2026cik,Giri:2026wgy,Roy:2026mco,Roy:2026duh,Pompili:2026tdf} or deviations from general relativity~\cite{Saini:2022igm,Narayan:2023vhm,Bhat:2024hyb}, nor systematic errors in the waveform models.
For this reason we do not attach a false-alarm probability to the Bayes factor, and test the main alternatives directly: a glitch, by the joint signal-and-glitch inference and by removing the LLO data around it, and an effect that mimics eccentricity only in the full signal, by the time-domain consistency test.
Associating a frequentist significance with the Bayes factor itself requires analyzing a large number of simulated signals, which is computationally prohibitive with the stochastic samplers used here but would become feasible with simulation-based inference~\cite{Dax:2021tsq,Dax:2022pxd,Gottel:2026rfo}, also in non-Gaussian noise~\cite{Raymond:2024xzj,Legin:2024gid}.

\section{Astrophysical implications}
\label{sec:astro}

\subsection{Formation channels}
\label{sec:channels}

An eccentricity $e \simeq 0.24$ at 10\,Hz is not expected from isolated binary evolution~\cite{1976IAUS...73...75P,1976ApJ...208L..61O,Bethe:1998bn,Belczynski:2001uc,Dominik:2012kk,1987ApJ...318..794H,Soberman:1997mq,King:1999me,Mandel:2015qlu,deMink:2016vkw}, since such binaries circularize long before they reach the band of ground-based detectors~\cite{Peters:1964zz}, and points to a dynamical origin.
We summarize below the main dynamical channels that can produce such an eccentricity and their predictions from the literature.\footnote{The predictions of the formation channels below are usually quoted at a GW peak frequency of 10\,Hz~\cite{Wen:2002km}, which for an eccentric orbit is higher than the orbit-averaged $(2,2)$-mode frequency used here~\cite{Vijaykumar:2024piy}: our $e \simeq 0.24$ corresponds to $e \simeq 0.4$ ($0.5$) when the peak frequency reaches 10\,Hz in the detector (source) frame, with a 90\% credible range of about $0.2$--$0.7$.}

\emph{Binary--single or binary--binary encounters in star clusters.}
In globular clusters (GCs), two black holes (BHs) can be captured through GW emission during a resonant binary--single~\cite{Samsing:2017xmd,Rodriguez:2017pec} or binary--binary~\cite{Zevin:2018kzq} encounter, and merge before the orbit has circularized.
In simulations of clusters, such captures are about 10\% of the mergers in the local Universe, at a rate of $\sim 1$--$2\,{\rm Gpc^{-3}\,yr^{-1}}$, and about 4\% of all cluster mergers have $e > 0.1$ at a peak frequency of 10\,Hz~\cite{Rodriguez:2018pss}.
Among the cluster mergers detectable at current sensitivity, those with measurable eccentricity are expected to have $e \sim 0.3$ at an orbit-averaged frequency of 10\,Hz ($0.1$--$0.5$ at 90\%) and an SNR of $\sim 20$, a population with which GW200129 is consistent~\cite{Singh:2025ojp}.
The masses and spins of its source are consistent with those of these mergers, which in the \texttt{CMC} catalog of cluster simulations~\cite{Kremer:2019iul} typically have mass ratio $q > 0.45$ and effective spin $|\chi_{\rm eff}| < 0.12$~\cite{Romero-Shaw:2025vbc}.

\emph{Hierarchical triples.}
A third body can drive a binary to high eccentricity through von Zeipel--Lidov--Kozai oscillations in field triples~\cite{Silsbee:2016djf,Antonini:2017ash,Rodriguez:2018jqu,Liu:2019gdc} or around the massive BH of a galactic nucleus~\cite{Antonini:2012ad,Fragione:2018yrb}.
For field triples with an inner binary of $30\,M_\odot$ and $20\,M_\odot$, about 7\% of the mergers have $e > 0.1$ at a peak frequency of 10\,Hz~\cite{Liu:2019gdc}, and the rate of mergers with eccentricities measurable with next-generation detectors is predicted to be comparable to or larger than that of globular clusters~\cite{Dorozsmai:2025jlu}.
For binaries around a massive BH, the fraction with $e > 0.1$ is $\sim 10$--$20\%$~\cite{Fragione:2018yrb}.
Merging binaries from field triples are expected to have primary masses below the pair-instability limit and a broad distribution of mass ratios~\cite{Dorozsmai:2025jlu}, consistent with those of the source of GW200129.
The spins of their eccentric mergers are expected to be aligned with each other, unlike those in clusters, but randomly tilted with respect to the orbital angular momentum~\cite{Rodriguez:2018jqu,Liu:2019gdc,Stegmann:2025shr}, so that a single measurement of $\chi_{\rm eff}$ consistent with zero, as for GW200129, does not distinguish the two channels~\cite{Stegmann:2025shr}.

\emph{Disks of active galactic nuclei.}
Binary--single encounters in the disk of an AGN can also produce eccentric mergers~\cite{Samsing:2020tda,Tagawa:2020jnc}.
The predictions depend strongly on the model of the disk: the fraction of mergers with $e \gtrsim 0.03$ at 10\,Hz is 8--30\% for isotropic encounters, or 10--70\% with $e \geq 0.3$ if the encounters are confined to the plane of the disk~\cite{Tagawa:2020jnc}, and models that include gas hardening predict a subpopulation at $e \gtrsim 0.8$~\cite{Vaccaro:2026nkp}.
Mergers of higher generations in AGN disks are predicted to have increasingly unequal masses and larger $|\chi_{\rm eff}|$~\cite{Vaccaro:2023cwr,Vaccaro:2026nkp}; the comparable masses and small effective spin of the source of GW200129 do not point to such a hierarchical merger.

\emph{Single--single captures in nuclear star clusters (NSCs) and GCs.}
Two single BHs can also be directly captured in an NSC~\cite{Hansen:1972jt, 1989ApJ...343..725Q, OLeary:2008myb} or in a GC~\cite{Hansen:1972jt, 1989ApJ...343..725Q, Kocsis:2006hq}.
In the case of NSCs, this channel predicts the highest eccentricities: more than 90\% of the detectable binaries have $e > 0.1$, and more than half have $e > 0.8$, when the peak frequency reaches 10\,Hz or, for the many that form at higher frequencies, at formation~\cite{Gondan:2020svr}.
The eccentricity inferred for GW200129 is within the predicted range, but below that of most of these binaries.
The predicted rate is $\sim 0.002$--$0.04\,{\rm Gpc^{-3}\,yr^{-1}}$~\cite{Rasskazov:2019gjw}.
In GCs, where most mergers involve binaries formed and hardened in binary-mediated encounters, single--single captures make up roughly 5\% of the BBH mergers of a typical cluster~\cite{Kremer:2019iul}.

Each of these channels can produce a merger with the eccentricity, masses, and spins of the source of GW200129.
Their relative contributions can be constrained with population analyses of eccentric events, through the fraction of eccentric mergers and the correlations of the eccentricity with the masses and spins~\cite{Zevin:2021rtf,Zeeshan:2026pga,Gupte:2026whi}.
As an illustration, Appendix~\ref{app:capture} examines the simplest of these scenarios, a single--single GW capture, in which the binary evolves under GW emission alone, so that its orbit in band determines the whole encounter.
Under this hypothesis, the binary would have been bound by a single, highly relativistic periastron passage, at a separation of $\simeq 2000$--$3000$\,km and a relative speed of $\simeq 0.26\,c$, followed by a few hundred passages before merger.
The data fix these periastron quantities but only bound the relative velocity at infinity from above, at a few thousand km/s, which is consistent with captures in GCs, in NSCs, or near the massive BH of a galactic nucleus.

\subsection{GW200129-like signals in next-generation detectors}
\label{sec:nextgen}

\begin{figure}[tp]
\includegraphics[width=\columnwidth]{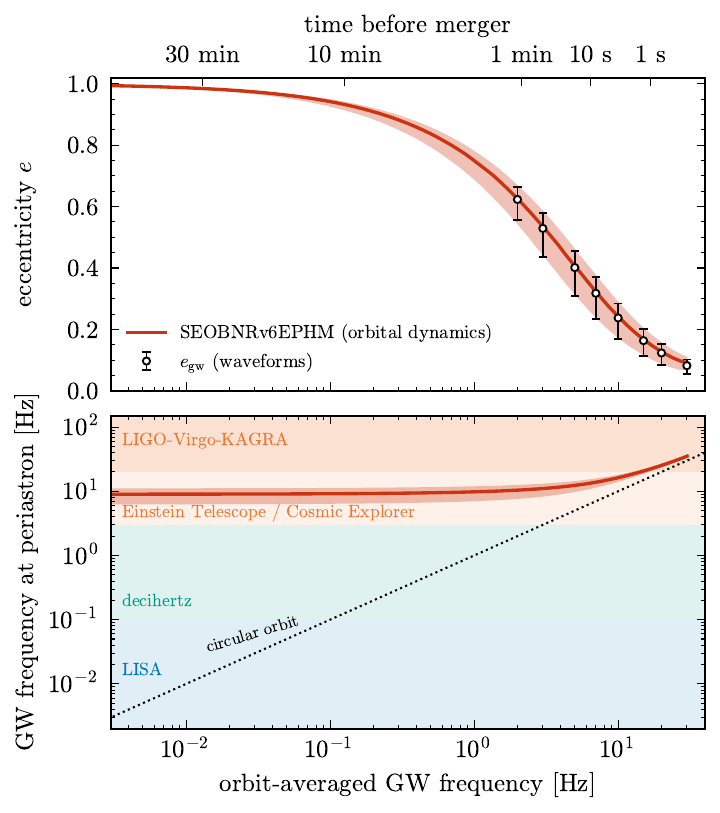}
\caption{Orbital evolution of the source of GW200129 back in time, from the equations of motion of \texttt{SEOBNRv6EPHM}.
Top: eccentricity against the orbit-averaged $(2,2)$-mode frequency in the detector frame, from the turning points of the orbit (red; median and 90\% credible interval), and $e_{\rm gw}$ measured from the waveforms (black).
The upper axis shows the median time before merger in the detector frame.
Bottom: $(2,2)$-mode frequency at periastron; the dotted line corresponds to a circular orbit.
The shaded bands indicate the approximate frequency ranges of LISA, of proposed decihertz detectors, of the Einstein Telescope and Cosmic Explorer, and of the LIGO--Virgo--KAGRA detectors.}
\label{fig:back_evolution}
\end{figure}

Assuming, as in Appendix~\ref{app:capture}, that the orbit evolves under GW emission alone, the backward evolution gives the eccentricity and the $(2,2)$-mode frequency (in particular, the periastron frequency) along the whole orbit for the posterior samples (Fig.~\ref{fig:back_evolution}).
The eccentricity grows quickly toward lower frequencies, from $e \simeq 0.24$ at 10\,Hz to $\simeq 0.75$ at 1\,Hz and $\simeq 0.94$ at 0.1\,Hz; it exceeds $0.98$ at 10\,mHz, about half an hour before merger, and approaches 1 at the capture (Table~\ref{tab:capture}).

The periastron separation $r_{\rm p}$ and relative speed $v_{\rm p}$ change only slowly from one passage to the next, and so does the frequency of the radiation emitted there.
The $(2,2)$-mode frequency at periastron, $f_{22} \simeq v_{\rm p}/(\pi r_{\rm p})$, never falls below $\simeq 9$\,Hz (6--11\,Hz at 90\% credibility) in the detector frame, however low the orbit-averaged frequency.
The radiation is therefore emitted in short bursts at periastron, at frequencies close to the band of ground-based detectors, and never in the millihertz band of LISA~\cite{LISA:2024hlh}.
A QC binary with the same masses would instead have been in the LISA band years before merger.
Only a few percent of the energy of each early orbit is radiated below 3\,Hz, and $\lesssim 1\%$ below 1\,Hz, so whether a decihertz detector could observe such a source depends on how far its sensitivity extends toward higher frequencies.
Whether a detector observes a given orbit thus depends on the frequency at periastron rather than on the orbit-averaged frequency: in the data analyzed here, which start at 20\,Hz, the $(2,2)$-mode frequency at periastron is in band only for the last one to two seconds before merger.
Next-generation detectors such as the Einstein Telescope~\cite{Punturo:2010zz,ET:2025xjr} and Cosmic Explorer~\cite{Reitze:2019iox}, with sensitivity down to a few Hz, would have \emph{every} periastron passage in band, from the earliest ones hours before merger.

Observing every passage would turn a source like that of GW200129 into a precision laboratory: its eccentricity and masses would be measured with a precision far beyond that of current detectors, and the long inspiral signal would probe the environment in which it formed.
We estimate this precision with a Fisher-matrix analysis using \texttt{GWFish}~\cite{Dupletsa:2022scg}, for a signal like GW200129 observed by the Einstein Telescope, in its triangular configuration with 10\,km arms, and two Cosmic Explorer detectors of 40 and 20\,km.
For a waveform starting at an orbit-averaged $(2,2)$-mode frequency of 5\,Hz, the network SNR is $\simeq 1170$ and the 90\% uncertainty on the eccentricity at 10\,Hz is $\simeq 5 \times 10^{-5}$.
Starting it at 0.2\,Hz instead, $\simeq 5.5$\,min before merger in the detector frame, adds most of the early periastron passages: the SNR grows by only $\simeq 10\%$, but the uncertainties on the eccentricity and on the detector-frame total mass shrink by an order of magnitude, to $\simeq 5 \times 10^{-6}$ and $\simeq 2 \times 10^{-3}\,M_\odot$.
From 5\,Hz, the latter is instead comparable to that of a QC binary with the same masses and spins.

The early passages would also make such a source a probe of its environment, through a line-of-sight acceleration of the binary, $\Gamma \equiv a_\parallel / c$, imparted for example by a nearby third body, which Doppler-modulates the signal with a phase that grows with its duration~\cite{Bonvin:2016qxr,Vijaykumar:2023tjg}.
Modeling it as a remap of the time-domain strain with constant $\Gamma$~\cite{Pompili:2026tdf}, we find that $\Gamma = 0$ would be excluded at 90\% credibility for $|\Gamma| \gtrsim 7 \times 10^{-5}\,{\rm s}^{-1}$ from 5\,Hz and $\gtrsim 1 \times 10^{-6}\,{\rm s}^{-1}$ from 0.2\,Hz, whereas the current data of GW200129 leave $\Gamma$ unconstrained~\cite{Pompili:2026tdf}.
The acceleration is partially degenerate with eccentricity, so that one can be mistaken for the other~\cite{Tiwari:2025aec,Roy:2026mco,Pompili:2026tdf}.
The early passages largely break this degeneracy~\cite{Takatsy:2026utt}: leaving $\Gamma$ free increases the uncertainty on the eccentricity more than fivefold from 5\,Hz, but by only $\simeq 30\%$ from 0.2\,Hz.
The accelerations expected in most formation environments are far smaller, $|\Gamma| \lesssim 10^{-9}\,{\rm s}^{-1}$ in GCs and galactic nuclei, even for captures within $\sim 0.01$\,pc of a massive BH~\cite{Tiwari:2023cpa,Inayoshi:2017hgw,Vijaykumar:2023tjg}.
However, a third body that remains bound at small separation after a binary--single encounter or GW capture in an AGN disk can produce $|\Gamma|$ up to $\sim 10^{-4}\,{\rm s}^{-1}$ in model-dependent predictions~\cite{Tagawa:2025tfd,Zwick:2025wkt}.
A bound of $10^{-6}\,{\rm s}^{-1}$, which excludes a $30\,M_\odot$ BH within $\simeq 0.02$\,AU of the binary along the line of sight (since $|\Gamma| \leq G m/(c\, r^2)$~\cite{Vijaykumar:2023tjg}), would therefore probe this channel with a single source like that of GW200129.

\section{Discussion}
\label{sec:discussion}

\subsection{GW200129 among eccentric candidates}
\label{sec:previous}

Several candidates for signals from eccentric binaries have been reported~\cite{Romero-Shaw:2020thy,Gayathri:2020coq,Romero-Shaw:2022xko,Iglesias:2022xfc,Gupte:2024jfe,Planas:2025jny,Morras:2025xfu,Xu:2025ajj,Planas:2025plq,Kacanja:2025kpr,Romero-Shaw:2025vbc,Gupte:2026whi,Malagon:2026uev,Clarke:2026cuw,Pompili:2026yxq,Jan:2026mnp,Maurya:2026wly,RazkinZufiaur:2026pnp}, all with Bayes factors favoring eccentricity, but none has been established confidently, for one or more of the following reasons:
\begin{itemize}
  \item \emph{Strength of the evidence.}
  Apart from GW200129, the Bayes factors reported for other candidates against QC hypotheses (spin-precessing where available) do not exceed $\log_{10}\mathcal{B} \simeq 1.7$.
  They are $\simeq 1.1$--$1.2$ for GW200208\_222617~\cite{Gupte:2024jfe,Pompili:2026yxq,Gamboa:2026ybr}, $\simeq 1.0$--$1.1$ for GW191204\_171526~\cite{RazkinZufiaur:2026pnp,Maurya:2026wly}, $\simeq 0.7$--$1.7$ for GW200105\_162426~\cite{Pompili:2026yxq,Gamboa:2026ybr,Jan:2025fps,Planas:2025plq}, and $\simeq 0.4$--$1.7$ for GW190521~\cite{Gamboa:2026ybr,Jan:2026mnp}.
  For GW231123\_135430, they are $\simeq 1$ or below, depending on the model and the analysis settings~\cite{Wang:2026lur,Gamboa:2026ybr,Xu:2025ajj,Malagon:2026uev}.
  For the other candidates they are below 1~\cite{Gupte:2026whi,Pompili:2026yxq,Gamboa:2026ybr,Xu:2025ajj}, including GW190701\_203306 once its glitch is marginalized over~\cite{Gupte:2026whi}.
  Since realistic prior odds of eccentric mergers are $\log_{10}(\mathcal{R}_{\rm e}/\mathcal{R}_{\rm qc}) \simeq -2.2$~\cite{Gupte:2024jfe,Gupte:2026whi}, none of these Bayes factors yields odds favoring eccentricity.
  For GW200129, in contrast, they are $\log_{10}\mathcal{B} \simeq 3.5$--$5.7$ ($2.9$--$4.8$) for a uniform (log-uniform) prior on $e$ for every treatment of the glitch that does not rely on a QC signal model (Table~\ref{tab:joint}).
  \item \emph{Waveform-model systematics.}
  Most analyses use models that include eccentricity but not spin precession~\cite{Romero-Shaw:2022xko,Gupte:2024jfe,Planas:2025jny,Pompili:2026yxq}, two effects that can be partially degenerate~\cite{Romero-Shaw:2022fbf,CalderonBustillo:2020xms,Tibrewal:2026jci}, or that do not cover the full inspiral-merger-ringdown signal~\cite{Morras:2025xfu}.
  The signals of GW190521 and GW231123\_135430~\cite{Romero-Shaw:2020thy,Gamba:2021gap,Jan:2026mnp,Chandra:2026voe,Wang:2026lur} are dominated by the merger and ringdown, for which current models do not include eccentricity effects, so that the support for eccentricity depends on how the models connect the eccentric inspiral to a QC merger-ringdown.
  For such high masses and eccentricities, the systematic errors of the models are poorly quantified.
  \item \emph{Data quality, priors, and significance.}
  The support for eccentricity depends on the treatment of a glitch that overlaps the signal for GW190701\_203306~\cite{Gupte:2026whi}, and on astrophysically motivated priors on the eccentricity, in particular for GW200105\_162426~\cite{Morras:2025xfu,Jan:2025fps,Planas:2025plq,Clarke:2026cuw}.
  GW200208\_222617 has a network SNR of only $\simeq 8$ and a high false-alarm rate~\cite{KAGRA:2021vkt,Romero-Shaw:2025vbc}.
\end{itemize}

For GW200129, the waveform-model systematics discussed above are less of a concern.
Progress in eccentric waveform modeling~\cite{Hinderer:2017jcs,Chiaramello:2020ehz,Khalil:2021txt,Ramos-Buades:2021adz,Gamboa:2024hli,Gamboa:2026jht,Nagar:2024dzj,Nagar:2024oyk,Planas:2025feq,Ramos-Buades:2026kbq,Paul:2024ujx,Maurya:2025shc,Klein:2018ybm,Klein:2021jtd,Morras:2025nlp,Morras:2026fho,Nee:2025nmh,Ravichandran:2026iec} has recently led to complete inspiral-merger-ringdown models of eccentric, spin-precessing binaries~\cite{Liu:2023ldr,Gamba:2024cvy,Albanesi:2025txj,Gamboa:2026ybr}.
One of them, \texttt{SEOBNRv6EPHM}, has been extensively validated against NR simulations of QC and eccentric, spin-precessing binaries from the SXS catalog~\cite{Scheel:2025jct}, and accurately recovers injected NR signals that are louder, more eccentric and more strongly precessing than GW200129~\cite{Gamboa:2026ybr}.
Like most eccentric inspiral-merger-ringdown models available, it includes eccentricity effects in the inspiral only, with a merger-ringdown calibrated to QC NR simulations~\cite{Gamboa:2026ybr}.
This does not affect GW200129: unlike for GW190521 and GW231123\_135430, the time-domain analyses show that its eccentricity is measured mostly from the last $\simeq 0.2$\,s of the inspiral, and that the data after merger alone do not constrain it (Sec.~\ref{sec:td}).

The analyses of GW200129 cited above, which compared eccentric, aligned-spin models with QC, spin-precessing ones, found odds favoring eccentricity with \texttt{gwsubtract} but not with the \texttt{BayesWave} reconstructions~\cite{Gupte:2024jfe,Planas:2025jny}.
The claim therefore depended on the treatment of the glitch, and it was not clear whether the preference would persist with both eccentricity and spin precession in the model.
With \texttt{SEOBNRv6EPHM}, the Bayes factors favored eccentricity against QC hypotheses with the same spin degrees of freedom for every treatment of the glitch, including the NLSUB mitigation, not analyzed before~\cite{Gamboa:2026ybr}.
The odds against \texttt{NRSur7dq4} were $\log_{10}\mathcal{O} \simeq 3.2$, $2.1$, and $1.3$ for the unmitigated, \texttt{gwsubtract}, and NLSUB data, and remained positive over the whole interval of the prior odds, down to 0.5 for NLSUB (Table~\ref{tab:odds}).
In contrast, for the data from which the \texttt{BayesWave} glitch reconstructions of Ref.~\cite{Payne:2022spz} were subtracted, the odds became marginal or mildly disfavored eccentricity (Table~\ref{tab:odds}).
This is consistent with these reconstructions, obtained with a QC signal model, absorbing part of the eccentric signal (Sec.~\ref{sec:injections}), but the treatment of the glitch remained the open alternative.

Our analyses address this alternative.
With the glitch modeled jointly with the signal, the odds favor eccentricity, with $\log_{10}\mathcal{O} \simeq 2.2$--$2.3$ against the two QC + precessing analyses for the median prior odds $\mathcal{R}_{\rm e}/\mathcal{R}_{\rm qc} = 0.006^{+0.023}_{-0.005}$ of Refs.~\cite{Gupte:2024jfe,Gupte:2026whi}, and $\log_{10}\mathcal{O} \geq 1.4$ over their 95\% credible interval (Table~\ref{tab:odds}).
The preference persists with a log-uniform prior on the eccentricity.
This prior places most of its weight at $e < 0.05$, which lowers its Bayes factors by $\simeq 0.5$; once this penalty is removed, they agree with those for the uniform prior to within $\simeq 0.3$ (Table~\ref{tab:joint}), so the odds hardly depend on the choice between the two.
Nor do they depend much on how eccentricities are distributed within the eccentric class.
Reweighting the posteriors to the universal distribution expected for dynamical channels (Eq.~(8) of Ref.~\cite{Rozner:2026jtj}), which falls as $\simeq e^{-31/19}$ at small $e$, changes $\log_{10}\mathcal{B}$ by at most $0.13$ for the treatments of the glitch that do not rely on a QC signal model.
We restrict this distribution to $e > 0.05$, since the binaries below this value are already counted as QC in the prior odds, and the distribution cannot be normalized at $e \to 0$.
For all these treatments, including the most conservative one, the signal-only analysis of the NLSUB data, the odds favor eccentricity over the whole 95\% credible interval of the prior odds ($\log_{10}\mathcal{O} \geq 0.5$; Table~\ref{tab:odds}).
To our knowledge, GW200129 is the only event that remains favored as eccentric once these prior odds are included~\cite{Gupte:2024jfe,Gupte:2026whi,Gamboa:2026ybr}, making it the most confident candidate to date for a signal from an eccentric binary.

\begin{table}[t]
\caption{Odds ratios of the eccentric + precessing (\texttt{SEOBNRv6EPHM}) analysis against the two QC + precessing analyses of the same data, for a uniform prior on $e$ and the prior odds $\mathcal{R}_{\rm e}/\mathcal{R}_{\rm qc} = 0.006^{+0.023}_{-0.005}$ of Refs.~\cite{Gupte:2024jfe,Gupte:2026whi}: $\log_{10}\mathcal{O}$ for the median prior odds and, in brackets, the range spanned by their 95\% credible interval.
The Bayes factors are in Table~\ref{tab:joint} and, for the \texttt{BayesWave} data, in Ref.~\cite{Gamboa:2026ybr}.
The cells are colored by the lower end of the range: green, darker for larger values, where the odds favor eccentricity over the whole interval of the prior odds, and orange to red where they do not.
The odds favor eccentricity over the whole interval for every treatment of the glitch except the \texttt{BayesWave} reconstructions of Ref.~\cite{Payne:2022spz} (A--C, three fair draws from its glitch posterior), which were obtained with a QC signal model and can therefore absorb part of the eccentric signal, biasing the odds against eccentricity (Sec.~\ref{sec:injections}).}
\label{tab:odds}
\renewcommand{\arraystretch}{1.2}
\begin{ruledtabular}
\begin{tabular}{lcc}
& \multicolumn{2}{c}{$\log_{10}\mathcal{O}$ against QC + precessing} \\
\cline{2-3}
Data & \texttt{SEOBNRv6EPHM}, $e = 0$ & \texttt{NRSur7dq4} \\
\hline
\multicolumn{3}{l}{\emph{Joint signal-and-glitch inference}} \\
Unmitigated & \cellcolor[rgb]{0.727,0.878,0.691} $2.2\;[1.4, 2.9]$ & \cellcolor[rgb]{0.716,0.873,0.687} $2.3\;[1.5, 2.9]$ \\
\hline
\multicolumn{3}{l}{\emph{Signal only~\cite{Gamboa:2026ybr}}} \\
Unmitigated & \cellcolor[rgb]{0.552,0.799,0.637} $3.4\;[2.7, 4.1]$ & \cellcolor[rgb]{0.591,0.816,0.649} $3.2\;[2.4, 3.8]$ \\
\texttt{gwsubtract} & \cellcolor[rgb]{0.693,0.863,0.680} $2.4\;[1.6, 3.1]$ & \cellcolor[rgb]{0.733,0.881,0.693} $2.1\;[1.4, 2.8]$ \\
NLSUB & \cellcolor[rgb]{0.836,0.928,0.725} $1.4\;[0.6, 2.1]$ & \cellcolor[rgb]{0.849,0.934,0.728} $1.3\;[0.5, 2.0]$ \\
\hline
\multicolumn{3}{l}{\emph{Signal only, glitch fit jointly with a QC signal~\cite{Payne:2022spz}}} \\
\texttt{BayesWave} A & \cellcolor[rgb]{0.921,0.579,0.546} $-1.0\;[-1.8, -0.3]$ & \cellcolor[rgb]{0.926,0.594,0.553} $-0.9\;[-1.7, -0.2]$ \\
\texttt{BayesWave} B & \cellcolor[rgb]{0.972,0.748,0.624} $0.2\;[-0.6, 0.9]$ & \cellcolor[rgb]{0.972,0.748,0.623} $0.2\;[-0.6, 0.9]$ \\
\texttt{BayesWave} C & \cellcolor[rgb]{0.982,0.779,0.638} $0.4\;[-0.3, 1.1]$ & \cellcolor[rgb]{0.970,0.742,0.621} $0.2\;[-0.6, 0.8]$ \\
\end{tabular}
\end{ruledtabular}

\end{table}

\subsection{Implications beyond GW200129}
\label{sec:beyond}

The methods used here are not specific to eccentricity or to GW200129.
Joint signal-and-glitch inference and time-domain consistency tests can be applied whenever a signal shows evidence for an effect beyond the standard QC, spin-precessing models, such as eccentricity, environmental effects or a deviation from general relativity, and the quality of the data is in doubt.
The caveat on glitch mitigation is equally general: a glitch reconstruction obtained jointly with a signal model that lacks the effect can absorb the part of the signal that the model cannot reproduce.
Subtracting it can then weaken the evidence for the effect, as we find for eccentricity.
This is the counterpart of the familiar bias of source parameters from a mismodeled glitch; it was anticipated in Ref.~\cite{Hourihane:2022doe} and is demonstrated here on a real event.
GW200129 is particularly exposed to this bias: it is loud, with SNRs of $\simeq 21$ in LLO and $\simeq 15$ in LHO, so the part of the eccentric signal that a QC model cannot reproduce is loud as well.
Most of it falls in LLO, the detector affected by the glitch and the one that carries most of the information on the eccentricity.
Since glitches are routinely subtracted in LVK analyses with \texttt{BayesWave} and a QC signal model~\cite{Hourihane:2022doe, LIGOScientific:2026ifv}, the evidence for eccentricity may have been weakened in other events in which mild signs of eccentricity and data-quality issues coincide, such as GW190701\_203306~\cite{Gupte:2026whi}.
Joint signal-and-glitch analyses with eccentric models, as done here, could clarify them; we leave such reanalyses to future work.

The same mechanism is a concern for the global fits envisaged for LISA~\cite{Littenberg:2023xpl,Katz:2024oqg,Deng:2025wgk}, in which many sources are inferred together with the noise and with instrumental glitches, which are themselves modeled with flexible components~\cite{Spadaro:2023muy,Muratore:2025knh}.
When a waveform model cannot fully describe a signal, shifts in its parameters absorb only part of the mismatch.
The rest is left in the residual, where any other component of the fit that overlaps with it can pick it up, as the wavelet does here with the eccentric modulation.
For a massive BH binary with an SNR of order $10^3$, small waveform inaccuracies can leave a residual with significant SNR, which the fit will attribute to whichever component overlaps it best, be it a glitch, another source or the noise model.
The parameters of the source are then biased as well, because its model is left to fit only the rest of the signal.
Reference~\cite{Duque:2026jop} studied a closely related problem for LISA catalogs: when overlapping sources are fitted with vacuum templates and subtracted before a target source is reanalyzed with a beyond-vacuum model, rather than fitted together with it, they absorb part of the effect.
This lowers the significance of a deviation and biases its parameters toward vacuum, consistent with the weaker evidence for eccentricity that we find after subtracting the \texttt{BayesWave} glitch reconstructions.
Their postprocessing (cf.\ their Fig.~1) corresponds to our analyses of the \texttt{BayesWave}-subtracted data, and their global fit to our joint analyses.

\section{Conclusions}
\label{sec:conclusions}

The evidence that GW200129 is a signal from an eccentric binary is robust to the treatment of the glitch in LLO.
With the glitch modeled jointly with the signal, the odds favor eccentricity, with $\log_{10}\mathcal{O} \simeq 2.2$--$2.3$ for realistic prior odds of eccentric mergers.
The same holds for every treatment of the glitch that does not rely on a QC signal model, making GW200129 the most confident candidate to date for a signal from an eccentric binary (Sec.~\ref{sec:previous}).
Each of the approaches of this work supports this conclusion:
\begin{itemize}
  \item \emph{The eccentricity does not rely on the data around the glitch.}
  The eccentricity inferred from the data before and after each cut time is consistent, as expected for an eccentric source and not for an effect that mimics eccentricity only in the full signal, and it is still measured when the LLO data before merger, which contain the glitch, are removed (Sec.~\ref{sec:td}).
  \item \emph{Eccentricity is strongly preferred even when every model can fit a glitch.}
  When the signal and the glitch are inferred jointly from the unmitigated data, the eccentric, spin-precessing model is strongly favored over the QC, spin-precessing models for both priors on the eccentricity, and does not require a glitch, whereas the QC models place one at the last resolved periastron passage of the eccentric signal.
  The eccentricity, $e = 0.29^{+0.05}_{-0.05}$, is consistent with that obtained from the data cleaned with auxiliary channels (Sec.~\ref{sec:joint}).
  \item \emph{Simulated signals reproduce this behavior.}
  In simulations without noise, the glitch estimated from auxiliary channels, added to a QC signal, is found by neither model, and the eccentricity is consistent with zero.
  Added to an eccentric signal, it reproduces the analyses of GW200129: the eccentric model recovers the injected eccentricity without a glitch, whereas the QC model finds one as in GW200129, with a similar probability and SNR, at the same time and frequency, and with a sum of signal and glitch that follows the eccentric signal (Sec.~\ref{sec:injections}).
\end{itemize}
Once eccentricity is included, we do not find strong support for spin precession for any treatment of the glitch.

A glitch like the one in LLO does not mimic eccentricity, whereas the reverse confusion does occur.
In the simulations, the glitch found by the QC model combines the injected glitch with the part of the eccentric signal that the QC model cannot reproduce, which contributes more than half of its SNR (Secs.~\ref{sec:inj_joint} and~\ref{sec:linear}).
For GW200129, the SNR of the glitch found by the QC models splits in a similar way between the glitch identified with auxiliary channels and the rest of the data, consistent with the same mechanism.
Modeling the glitch therefore does not remove the bias of an incomplete signal model, and can hide the evidence for what is missing.
Glitch reconstructions obtained jointly with QC signal models~\cite{Payne:2022spz} can thus absorb part of the eccentric signal, consistent with the support for eccentricity being weakest for the data cleaned with such reconstructions~\cite{Gupte:2024jfe,Planas:2025jny,Gamboa:2026ybr}.

An eccentricity $e \simeq 0.24$--$0.29$ at 10\,Hz is not expected from isolated binary evolution and points to a dynamical origin (Sec.~\ref{sec:astro}).
Under the single--single capture hypothesis, the binary would have been bound by a single, highly relativistic periastron passage.
The data fix this passage but only bound the relative velocity at infinity from above, consistent with a capture in a GC, an NSC, or near a massive BH (Appendix~\ref{app:capture}).
The eccentricity, masses, and spins of the source of GW200129 are otherwise compatible with several dynamical formation channels, which a single event at current sensitivity does not distinguish.

In GW200129, the same excess power can be attributed to a glitch or to eccentricity, and which interpretation is favored depends on whether the signal model fitted together with the glitch includes eccentricity.
Joint analyses with eccentric models of the other candidates could establish which of them are eccentric, and build the population needed to tell the formation channels apart.
As detectors become more sensitive, what waveform models miss will grow louder along with the signals, and more signals will overlap with glitches, so the same ambiguity could arise for environmental effects and deviations from general relativity.
Establishing any such effect when the quality of the data is in doubt will then require modeling glitches jointly with a signal model that includes the effect, and testing that the measurement is consistent across different portions of the data, as for GW200129.

\section*{Acknowledgments}
We are grateful to Sophie Bini, Maximilian Dax, Stephen Green, Coleman Miller, Peter James Nee, and to the participants of the workshop ``Binary compact objects on eccentric orbits and their gravitational-wave signatures'' at the Corfu Summer Institute for helpful discussions and feedback.
The computational work for this manuscript was carried out on the \texttt{Hypatia} computer cluster at the Max Planck Institute for Gravitational Physics in Potsdam.
L.P. is supported by a UKRI Future Leaders Fellowship (grant number MR/Y018060/1).
A.B. and A.G. are supported in part by the European Research Council (ERC) Horizon Synergy Grant ``Making Sense of the Unexpected in the Gravitational-Wave Sky'' (GWSky-101167314).
This material is based upon work supported by NSF's LIGO Laboratory which is a major facility fully funded by the National Science Foundation.
This research has made use of data or software obtained from the Gravitational Wave Open Science Center (gwosc.org), a service of LIGO Laboratory, the LIGO Scientific Collaboration, the Virgo Collaboration, and KAGRA.
LIGO Laboratory and Advanced LIGO are funded by the United States National Science Foundation (NSF) as well as the Science and Technology Facilities Council (STFC) of the United Kingdom, the Max-Planck-Society (MPS), and the State of Niedersachsen/Germany for support of the construction of Advanced LIGO and construction and operation of the GEO600 detector.
Additional support for Advanced LIGO was provided by the Australian Research Council.
Virgo is funded, through the European Gravitational Observatory (EGO), by the French Centre National de Recherche Scientifique (CNRS), the Italian Istituto Nazionale di Fisica Nucleare (INFN) and the Dutch Nikhef, with contributions by institutions from Belgium, Germany, Greece, Hungary, Ireland, Japan, Monaco, Poland, Portugal, Spain.
KAGRA is supported by Ministry of Education, Culture, Sports, Science and Technology (MEXT), Japan Society for the Promotion of Science (JSPS) in Japan; National Research Foundation (NRF) and Ministry of Science and ICT (MSIT) in Korea; Academia Sinica (AS) and National Science and Technology Council (NSTC) in Taiwan.

\section*{Data availability}

The posterior samples of the analyses of GW200129 presented in this work are available at \href{https://doi.org/10.5281/zenodo.24685651}{doi:10.5281/zenodo.24685651}.
The samples from the frequency-domain signal-only analyses are part of the data release of Ref.~\cite{Gamboa:2026ybr}, available at \href{https://doi.org/10.5281/zenodo.22065790}{doi:10.5281/zenodo.22065790}.
\texttt{SEOBNRv6EPHM} is implemented in the \texttt{pyseobnr} package~\cite{Mihaylov:2023bkc}, and will be made publicly available after its upcoming review within the LVK Collaboration.

\section*{AI Use Disclosure}
The authors acknowledge the use of Claude (Claude Opus 5.5 and Claude Fable 5.1, Anthropic) to assist with writing and debugging analysis code and to refine the language of the manuscript.
The authors reviewed and verified all output and take full responsibility for the content of this work.

\appendix

\section{Source parameters of GW200129}
\label{app:params}

\begin{table}[b]
\caption{Source parameters of GW200129 from the eccentric + precessing (\texttt{SEOBNRv6EPHM}) analyses with a uniform prior on $e$: source-frame component masses $m_{1,2}^{\rm src}$ and total mass $M^{\rm src}$, mass ratio $q = m_2/m_1$, effective and precessing spins, eccentricity at 10\,Hz, luminosity distance and redshift (median and 90\% credible interval).}
\label{tab:params}
\renewcommand{\arraystretch}{1.25}
\begin{ruledtabular}
\begin{tabular}{lccc}
 & Unmitigated & \texttt{gwsubtract} & NLSUB \\
 & signal and glitch & signal only & signal only \\
\hline
$m_1^{\rm src}\,[M_\odot]$ & $35.4^{+4.2}_{-4.3}$ & $35.3^{+4.0}_{-4.0}$ & $35.2^{+3.9}_{-4.2}$ \\
$m_2^{\rm src}\,[M_\odot]$ & $24.8^{+3.7}_{-3.5}$ & $25.3^{+3.5}_{-3.4}$ & $25.7^{+3.5}_{-3.3}$ \\
$M^{\rm src}\,[M_\odot]$ & $60.2^{+3.3}_{-2.9}$ & $60.5^{+3.4}_{-2.9}$ & $60.8^{+3.4}_{-3.0}$ \\
$q$ & $0.70^{+0.20}_{-0.15}$ & $0.72^{+0.19}_{-0.15}$ & $0.73^{+0.19}_{-0.14}$ \\
$\chi_{\rm eff}$ & $-0.01^{+0.09}_{-0.08}$ & $0.01^{+0.09}_{-0.08}$ & $0.03^{+0.08}_{-0.09}$ \\
$\chi_{\rm p}$ & $0.32^{+0.30}_{-0.21}$ & $0.27^{+0.31}_{-0.19}$ & $0.27^{+0.29}_{-0.19}$ \\
$e$ & $0.29^{+0.05}_{-0.05}$ & $0.26^{+0.05}_{-0.07}$ & $0.24^{+0.05}_{-0.07}$ \\
$d_L\,[{\rm Mpc}]$ & $750^{+292}_{-291}$ & $772^{+315}_{-290}$ & $809^{+304}_{-305}$ \\
$z$ & $0.15^{+0.05}_{-0.06}$ & $0.16^{+0.06}_{-0.06}$ & $0.16^{+0.05}_{-0.06}$ \\
\end{tabular}
\end{ruledtabular}

\end{table}

Table~\ref{tab:params} lists the source parameters of GW200129 from the eccentric + precessing (\texttt{SEOBNRv6EPHM}) analyses with the uniform prior on eccentricity, for the three main treatments of the glitch: the NLSUB and \texttt{gwsubtract} data with a signal-only model~\cite{Gamboa:2026ybr}, and the unmitigated data with the joint signal-and-glitch model of Sec.~\ref{sec:joint_methods}.
The three analyses give consistent results, with small differences that reflect the systematic uncertainty in the treatment of the glitch but do not affect the preference for eccentricity.

\section{Time-domain reconstructions}
\label{app:td}

\begin{figure*}[p]
\includegraphics[width=0.9\textwidth]{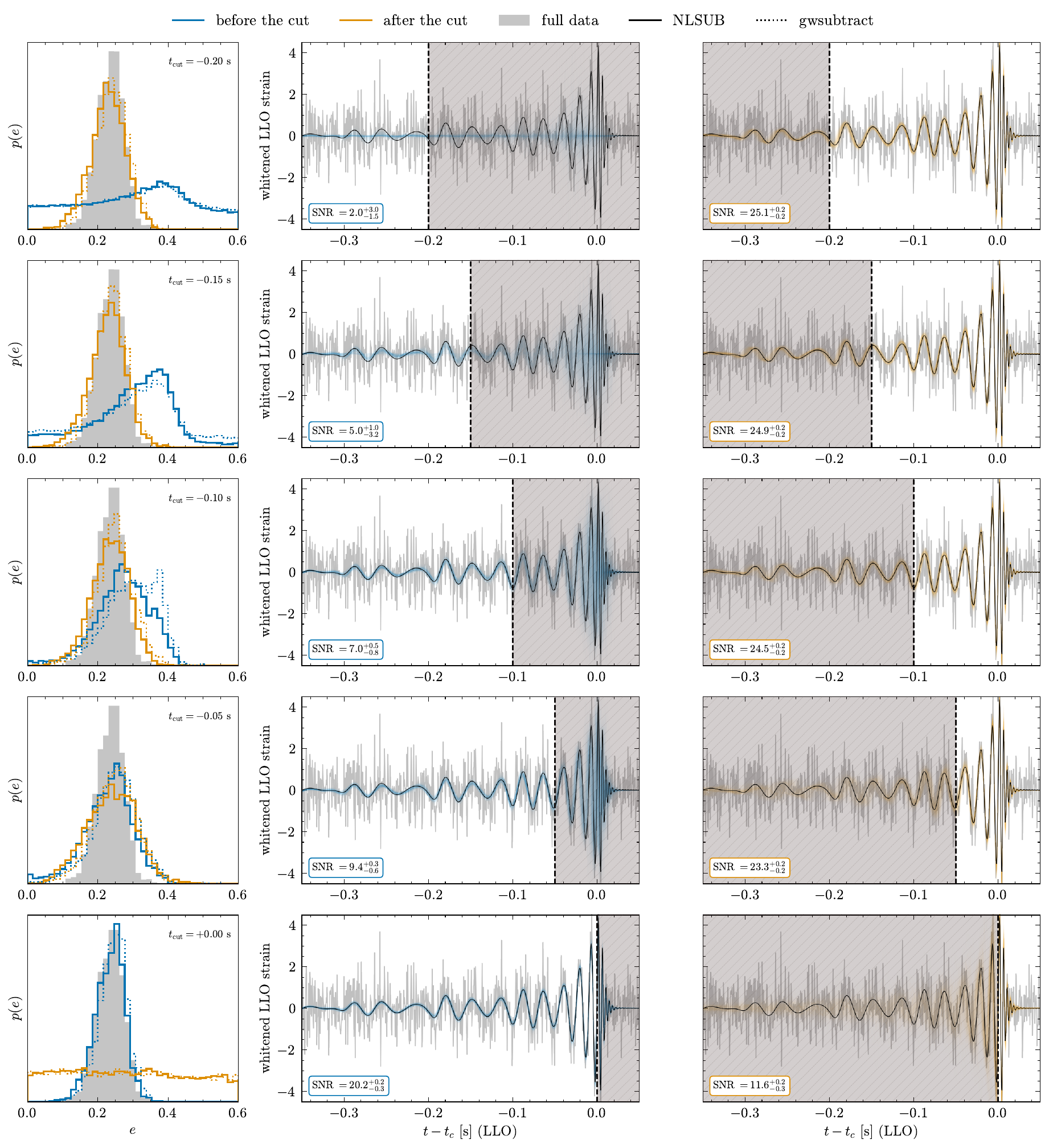}
\caption{Time-domain analyses with the cut applied in both detectors.
Each row is one cut time $t_{\rm cut}$ (dashed vertical line).
Left: eccentricity posterior from the data before the cut (blue) and after the cut (orange), for the NLSUB (solid) and \texttt{gwsubtract} (dotted) LLO data, and from the full NLSUB data (gray).
Middle and right: whitened NLSUB LLO data (light gray) with 500 posterior draws of the signal reconstructed from the data before (middle) and after (right) the cut, and the median reconstruction from the full NLSUB data (black).
The hatched region is the data not used by that analysis; the reconstructions are drawn over the full time range, so they extend into it.
Times are measured from the merger time $t_c$ in LLO.}
\label{fig:td_both}
\end{figure*}

\begin{figure*}[p]
\includegraphics[width=0.9\textwidth]{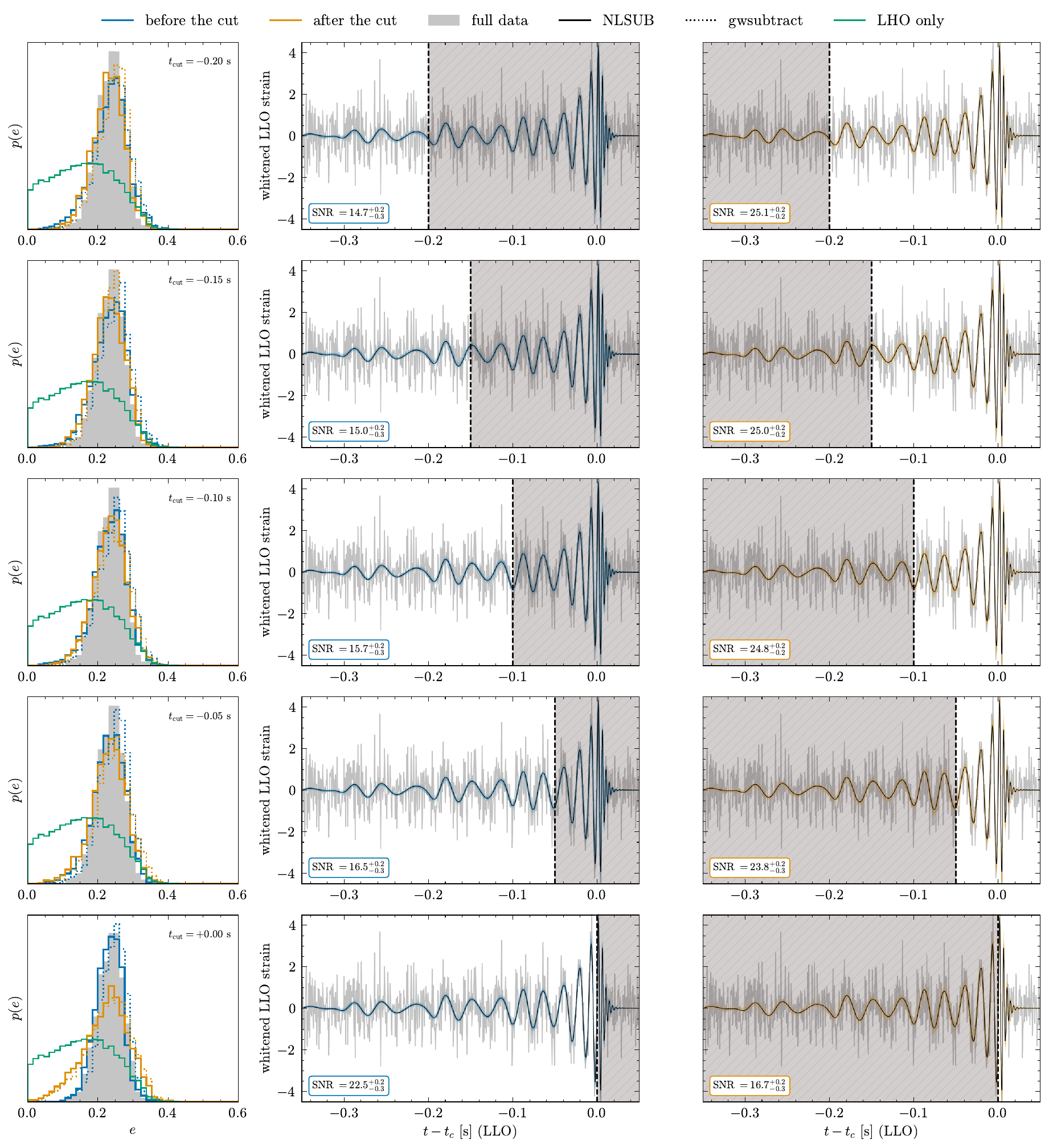}
\caption{As in Fig.~\ref{fig:td_both}, but with the cut applied in LLO only, keeping the full LHO data.
The green line in the left panels is the eccentricity posterior from the analysis of the LHO data alone.}
\label{fig:td_L1}
\end{figure*}

Figures~\ref{fig:td_both} and~\ref{fig:td_L1} show, for each cut time, the eccentricity posteriors of the time-domain analyses of Sec.~\ref{sec:td} together with the signal reconstructed from the data before and after the cut, for cuts in both detectors and in LLO only, respectively.
When the cut is applied in both detectors, the signal reconstructed from the data on either side of the cut extends into the data that the analysis did not see and follows the reconstruction from the full data, once the analyzed data have enough SNR to constrain the signal.
When the cut is applied in LLO only, the full LHO data keep the signal well constrained at every cut.
The eccentricity posteriors from the data before and after the cut are both narrower than that from the LHO data alone and agree with the full-data result.

\section{Posteriors of the injection with the eccentric signal and the glitch}
\label{app:inj}

\begin{figure*}[tp]
\includegraphics[width=0.75\textwidth]{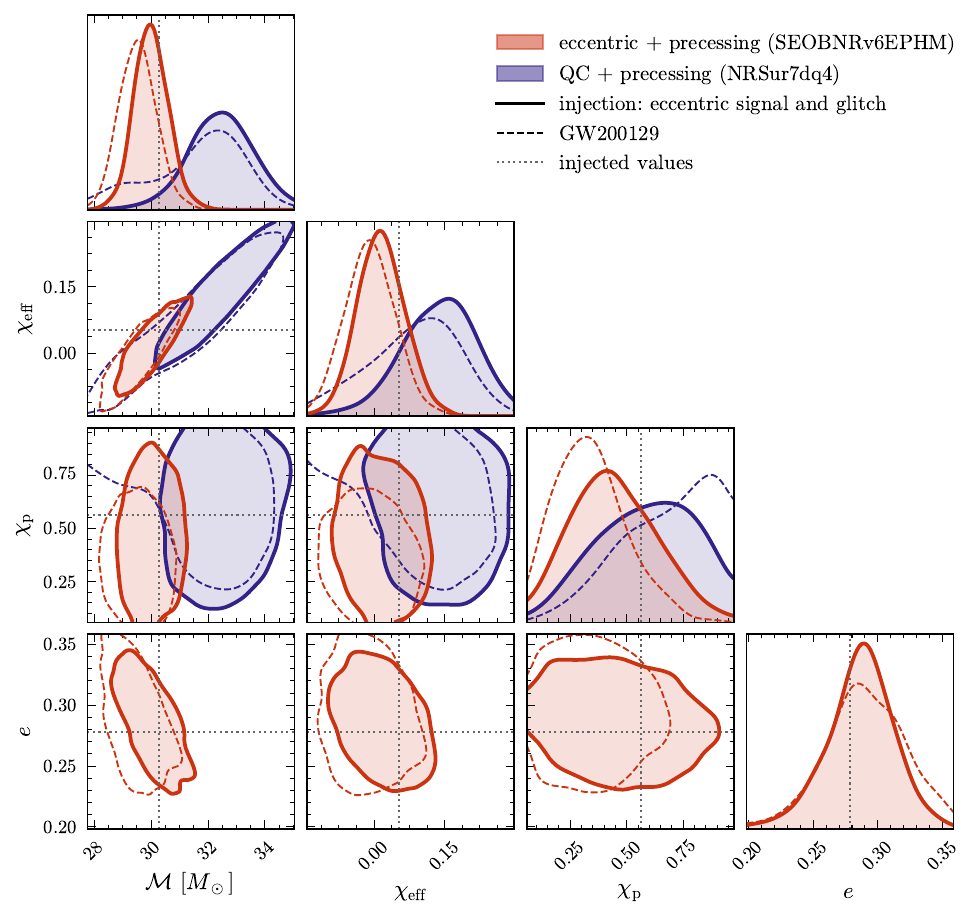}
\caption{Posteriors on the detector-frame chirp mass, effective spin, effective precessing spin and eccentricity at 10\,Hz from the joint analyses eccentric + precessing (\texttt{SEOBNRv6EPHM}, red) and QC + precessing (\texttt{NRSur7dq4}, indigo) of the zero-noise injection with the eccentric signal and the glitch (solid, filled) and of GW200129 (dashed): one-dimensional marginals and 90\% credible regions.
The dotted lines are the injected values.}
\label{fig:inj_corner}
\end{figure*}

Figure~\ref{fig:inj_corner} compares the posteriors of the joint analyses of the zero-noise injection with the eccentric signal and the glitch (Sec.~\ref{sec:inj_joint}) with those of GW200129: for both signal models, they agree within their widths.
The eccentric + precessing analysis recovers the injected values of all parameters within their 90\% credible intervals, whereas the QC + precessing analysis recovers a biased chirp mass.
The larger chirp mass of the QC + precessing analyses of GW200129 is consistent with the same bias.

\section{The single--single GW capture hypothesis for GW200129}
\label{app:capture}
\label{sec:capture}

We examine here the simplest dynamical formation scenario, a single--single GW capture.
Two unbound BHs approach each other from infinity with relative velocity $v_\infty$, become bound by the energy radiated at their first periastron passage, and then evolve under GW emission alone.
This channel is not expected to be the most common, but it is the cleanest: the parameters of the binary at 10\,Hz determine the whole earlier orbit, which illustrates the velocities, separations, and timescales of a dynamical encounter.
Assuming this scenario for the source of GW200129, we evolve backward in time the posterior samples of the eccentric + precessing (\texttt{SEOBNRv6EPHM}) analysis of the NLSUB data~\cite{Gamboa:2026ybr} (Table~\ref{tab:params}).
We use the \texttt{SEOBNRv6EPHM} equations of motion, which include relativistic effects up to high post-Newtonian orders and are calibrated to NR simulations.
The results are illustrative and would not change qualitatively for the other analyses in this work.
In this appendix, $M^{\rm src}$ denotes the source-frame total mass, and lengths and times are given in the source frame.

\subsection{Backward evolution}
\label{app:capture_infinity}

Under this hypothesis, the evolution is integrated backward from 10\,Hz until the orbit is unbound (i.e., until the energy of the binary exceeds its rest-mass energy, $E > M^{\rm src} c^2$) well before the first periastron passage.
For each radial orbit we compute the orbit-averaged $(2,2)$-mode frequency and the eccentricity from the periastron and apastron separations, $e = (r_{\rm a} - r_{\rm p})/(r_{\rm a} + r_{\rm p})$ (at 2--30\,Hz, where $e_{\rm gw}$ can be measured from the waveform, the two eccentricities differ by less than $0.01$).
On the incoming leg, far from the first periastron, the dynamics reduce to those of a hyperbolic Keplerian orbit, and the quantities of interest can be expanded in powers of $u = GM^{\rm src}/(c^2 r)$: the relative speed satisfies $v^2/c^2 = 2\epsilon_\infty + 2u + O(u^2)$, with $\epsilon_\infty = (E - M^{\rm src} c^2)/(\mu c^2)$ the energy per unit reduced mass $\mu$ at infinity.
In this regime, the energy and orbital angular momentum $p_\varphi$ of the binary approach constants.
We fit each of $v^2$, $E$ and $p_\varphi$ with polynomials in $u$ of degrees two to four over the outer part of the leg, and take the mean of the intercepts as the value at infinity and their spread as its error; we denote by $L_\infty$ the value of $p_\varphi$ at infinity.
From the intercepts we obtain $v_\infty$, the Keplerian eccentricity at infinity, $e_\infty = \sqrt{1 + 2 \epsilon_\infty \hat L_\infty^2}$ with $\hat L_\infty = c\,L_\infty/(G M^{\rm src} \mu)$, and the impact parameter $b_\infty = L_\infty / p_\infty$.
Here, $p_\infty = \mu c \sqrt{\gamma_\infty^2 - 1}$ is the relative momentum at infinity, and the relative Lorentz factor $\gamma_\infty$ follows from the energy map of the EOB Hamiltonian, $(E/M^{\rm src} c^2)^2 = 1 + 2\nu(\gamma_\infty - 1)$, with $\nu = \mu/M^{\rm src}$.
As a consistency check, the two independent extrapolations of $v$ and $E$ agree, $\epsilon_\infty \leftrightarrow v_\infty^2/(2c^2)$, to better than $10^{-4}$ for all the samples.
The separation, speed, and time of the first periastron passage are read off from a cubic spline of the dynamics around the minimum of $r$.

\subsection{Maximum-likelihood sample}
\label{sec:maxL_sample}

\begin{figure}[tp]
\includegraphics[width=\columnwidth]{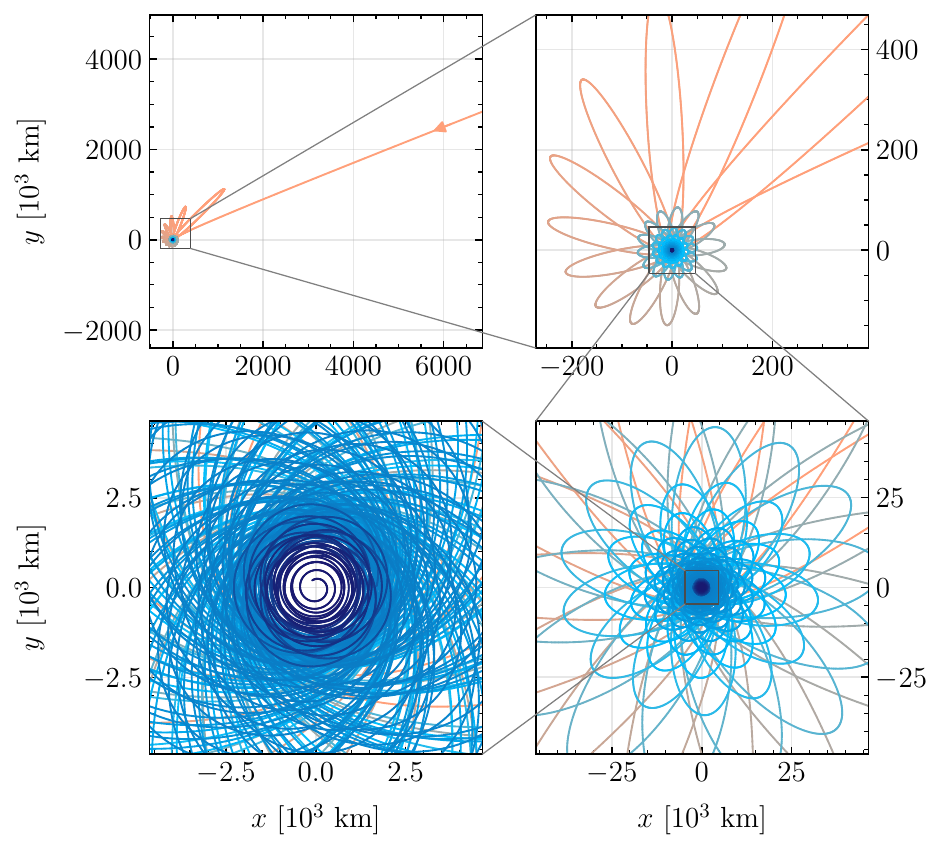}
\caption{Center-of-mass trajectory in the orbital plane of the maximum-likelihood sample of the eccentric + precessing (\texttt{SEOBNRv6EPHM}) analysis of the NLSUB data.
The binary is evolved backward until well before the first periastron passage ($4 \times 10^7\,GM^{\rm src}/c^3 \simeq 200$\,min before 10\,Hz).
The top-left panel shows the inner half of the incoming leg, followed by three successive zooms in clockwise order; the box in each panel marks the region shown in the next one.
The BHs become bound at the first periastron passage, $\simeq 2150$\,km from each other, and the orbit then shrinks and circularizes over $210$ periastron passages until the plunge, at the center of the bottom-left panel.
The curve color evolves with time (orange $\to$ blue $\to$ dark blue) to relate the trajectory to the plots in Fig.~\ref{fig:e_r_v_maxL}; in particular, dark blue marks the portion with orbit-averaged GW frequency above 10\,Hz.
}
\label{fig:trajectory_maxL}
\end{figure}

\begin{figure}[tp]
\includegraphics[width=\columnwidth]{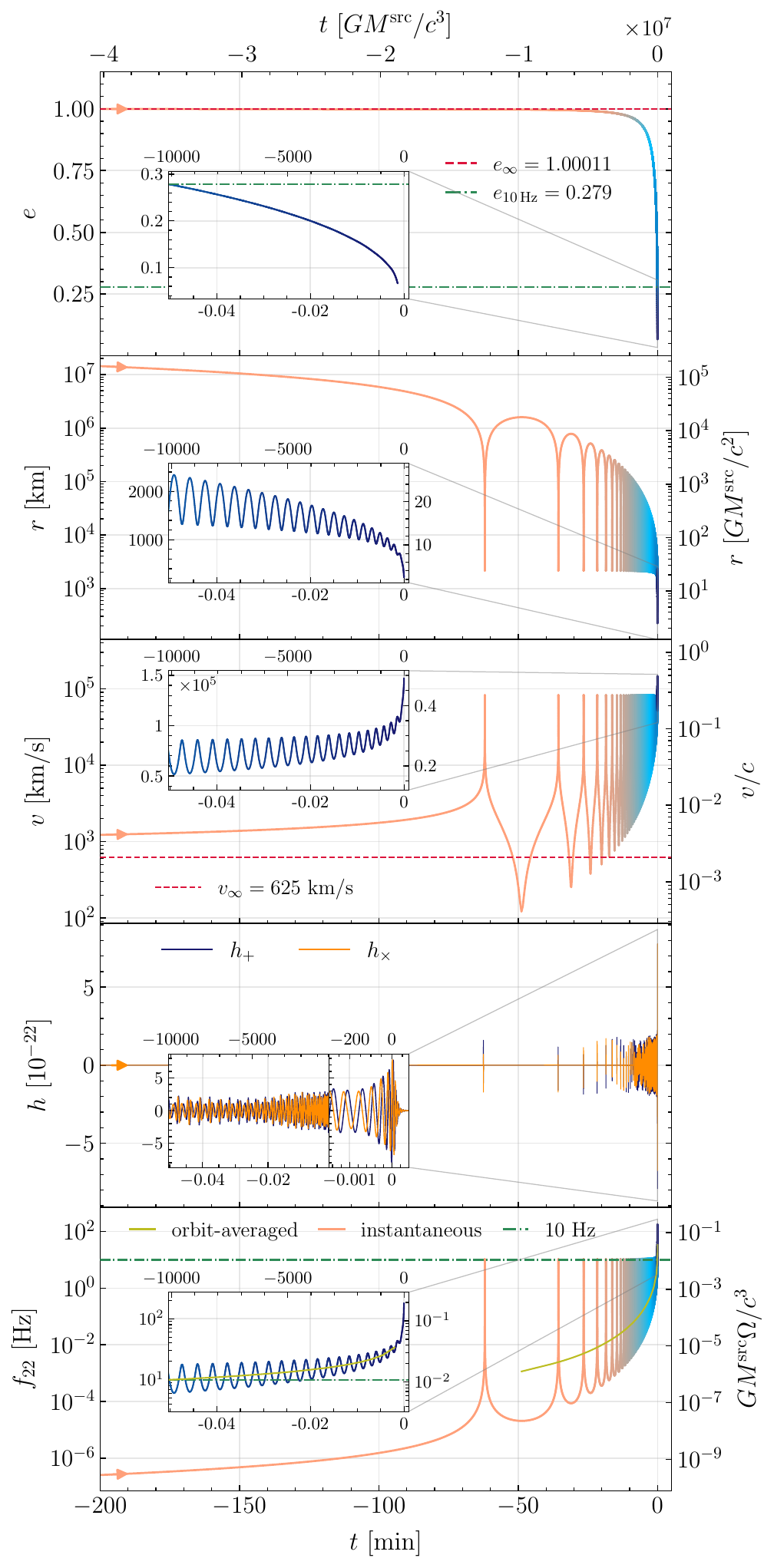}
\vspace{-17pt}
\caption{ Backward evolution of the maximum-likelihood sample of the eccentric + precessing (\texttt{SEOBNRv6EPHM}) analysis of the NLSUB data, against the source-frame time before merger (top axis in units of $GM^{\rm src}/c^3$).
From top to bottom: eccentricity $e = (r_{\rm a} - r_{\rm p})/(r_{\rm a} + r_{\rm p})$; separation; relative velocity; plus (blue) and cross (orange) GW polarizations; and detector-frame frequency of the $(2,2)$ mode, instantaneous (colored) and averaged over each radial orbit (yellow), with the right axis in terms of the dimensionless orbital frequency $GM^{\rm src}\Omega/c^3$.
The curves are colored by time as in Fig.~\ref{fig:trajectory_maxL}.
Dashed lines: $e_\infty$ and $v_\infty$ of the orbit extrapolated to infinite separation.
Dash-dotted lines: the eccentricity at 10\,Hz and the 10\,Hz reference frequency.
The first periastron passage, at $-62$\,min, binds the binary and produces the spike in $r$ and $v$ and the first burst of GWs.
The insets show the last $\simeq 3$\,s before merger, from 10\,Hz; for the polarizations, the right part of the inset zooms on the last $300\,GM^{\rm src}/c^3$ before merger and $80\,GM^{\rm src}/c^3$ after it.
}
\label{fig:e_r_v_maxL}
\vspace{-6pt}
\end{figure}

We show in Fig.~\ref{fig:trajectory_maxL} the center-of-mass-frame trajectory in the orbital plane, and in Fig.~\ref{fig:e_r_v_maxL} the eccentricity $e$, separation $r$, relative speed $v$, GW polarizations $h_+$ and $h_\times$, and $(2,2)$-mode GW frequency of the maximum-likelihood sample.
This sample, which is the signal injected in Sec.~\ref{sec:inj_joint}, corresponds to a binary with mass ratio $q \simeq 0.79$, source-frame total mass $M^{\rm src} \simeq 60.5\,M_\odot$, $\chi_{\rm p} \simeq 0.56$, $\chi_{\rm eff} \simeq 0.05$, and $e \simeq 0.28$ at an orbit-averaged GW frequency of 10\,Hz.

The BHs approach from infinity on a nearly parabolic orbit (Table~\ref{tab:capture}).
At the first periastron passage, about an hour before merger, they pass each other at more than a quarter of the speed of light: the encounter is highly relativistic, and the energy radiated in this single passage binds the binary.
Over the following $\simeq 200$ periastron passages, the periastron separation and speed change only slowly, whereas the apastron shrinks by orders of magnitude (Fig.~\ref{fig:trajectory_maxL}).
During this process, the orbit circularizes to $e \simeq 0.28$ at 10\,Hz, $\simeq 3$\,s before merger.

\subsection{Posterior samples}
\label{sec:capture_samples}

\begin{table}[t]
\caption{Orbital parameters of the source of GW200129 under the single--single capture hypothesis, obtained from the backward evolution with \texttt{SEOBNRv6EPHM} of the maximum-likelihood sample (left column) and of $4000$ posterior samples (right column; medians with 90\% credible intervals) of the eccentric + precessing analysis of the NLSUB data.
The upper block lists the quantities set by the periastron, which the data constrain: separation $r_{\rm p}$ and relative speed $v_{\rm p}$ of the first periastron passage; number of periastron passages before merger $N_{\rm p}$; largest relative velocity at infinity at which a capture is possible, $v_{\max}$; and orbital angular momentum $L_\infty$ at infinite separation.
The lower block (marked with $\dagger$) lists the prior-driven quantities: relative velocity $v_\infty$, eccentricity $e_\infty$, and impact parameter $b_\infty$ at infinite separation; and time before merger $t_{\rm p}$ of the first periastron passage.
The data constrain $v_\infty$ only through the bound $v_\infty < v_{\max}$.
Lengths and times are in the source frame.}
\label{tab:capture}
\renewcommand{\arraystretch}{1.25}
\begin{ruledtabular}
\begin{tabular}{lcc}
 & Max.\ likelihood & Posterior \\
\hline
$r_{\rm p}\,[{\rm km}]$ & $2150$ & $2390^{+700}_{-330}$ \\
$r_{\rm p}\,$$[GM^{\rm src}/c^2]$ & $24.1$ & $26.7^{+7.4}_{-3.5}$ \\
$v_{\rm p}\,[10^3\,{\rm km/s}]$ & $82.7$ & $78.8^{+5.2}_{-8.4}$ \\
$v_{\rm p}/c$ & $0.276$ & $0.263^{+0.017}_{-0.028}$ \\
$N_{\rm p}$ & $210$ & $282^{+249}_{-86}$ \\
$v_{\max}\,[{\rm km/s}]$ & $3240$ & $2660^{+740}_{-920}$ \\
$v_{\max}/c$ & $0.0108$ & $0.0089^{+0.0025}_{-0.0031}$ \\
$L_\infty\,[\mu GM^{\rm src}/c]$ & $7.23$ & $7.60^{+0.91}_{-0.47}$ \\[4pt]
\hline
\noalign{\vskip 4pt}
$v_\infty\,[{\rm km/s}]$$^\dagger$ & $625$ & $1770^{+1140}_{-1200}$ \\
$v_\infty/c$$^\dagger$ & $0.0021$ & $0.0059^{+0.0038}_{-0.0040}$ \\
$e_\infty$$^\dagger$ & $1.0001$ & $1.0010^{+0.0014}_{-0.0009}$ \\
$b_\infty\,[10^3\,{\rm km}]$$^\dagger$ & $311$ & $118^{+270}_{-51}$ \\
$b_\infty\,$$[GM^{\rm src}/c^2]$$^\dagger$ & $3470$ & $1310^{+3030}_{-560}$ \\
$t_{\rm p}\,[{\rm h}]$$^\dagger$ & $1.03$ & $4.1^{+79}_{-2.9}$ \\
\end{tabular}
\end{ruledtabular}
\end{table}

We repeat the same procedure for $4000$ posterior samples of the \texttt{SEOBNRv6EPHM} analysis of the NLSUB data (Table~\ref{tab:capture}).
Under the capture hypothesis, the two BHs are captured at a separation $r_{\rm p} = 26.7^{+7.4}_{-3.5}\,GM^{\rm src}/c^2$, i.e., $2390^{+700}_{-330}$\,km, passing each other at $v_{\rm p} = 0.263^{+0.017}_{-0.028}\,c$, with $282^{+249}_{-86}$ periastron passages in total.
The separation and speed of the first periastron passage are well constrained, whereas $v_\infty$, $e_\infty - 1$, $b_\infty$ and the time of the capture vary by an order of magnitude across the posterior.

\begin{figure*}[tp]
\includegraphics[width=\textwidth]{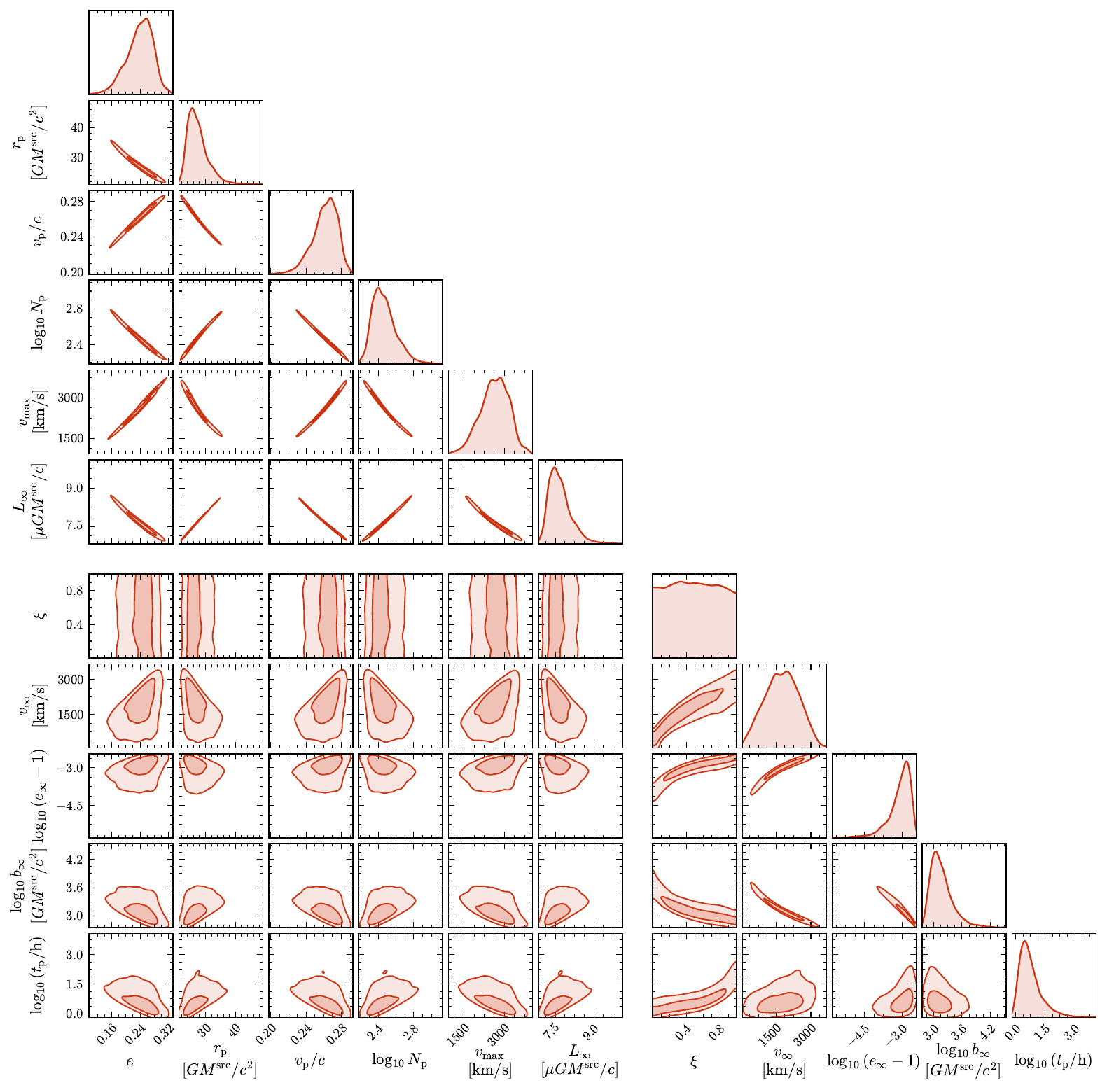}
\caption{Capture parameters of the source of GW200129 under the single--single GW capture hypothesis, for the $4000$ posterior samples of Table~\ref{tab:capture}.
The upper-left block displays quantities set by the periastron, which the data constrain: eccentricity at 10\,Hz, separation $r_{\rm p}$ and relative speed $v_{\rm p}$ of the first periastron passage, number of periastron passages before merger $N_{\rm p}$, largest relative velocity at infinity at which a capture is possible, $v_{\max}$, and orbital angular momentum at infinity $L_\infty$.
The lower-right block shows $\xi = E_\infty/\Delta E_1$, and the quantities that depend on it: the relative velocity $v_\infty = v_{\max}\,\xi^{1/2}$, eccentricity $e_\infty$, and impact parameter $b_\infty$ at infinite separation, and the time before merger $t_{\rm p}$ of the first periastron passage.
The prior on $\xi$ is uniform for any prior on the eccentricity that is smooth on the scale over which $\xi$ completes a cycle; its posterior is uniform as well, and independent of the quantities in the upper-left block.
One-dimensional marginals and 50\% and 90\% credible regions.}
\label{fig:corner_capture}
\end{figure*}

The capture parameters fall into two groups (Fig.~\ref{fig:corner_capture} and Table~\ref{tab:capture}).
Since the periastron separation changes only slowly along the bound orbits, successive periastron passages radiate nearly the same energy, and backward in time the energy of the binary increases in nearly equal steps, one per passage.
The binary is unbound before the first passage and bound after it, so its energy at infinity, $E_\infty = E - M^{\rm src} c^2 = \mu c^2 \epsilon_\infty \simeq \mu v_\infty^2/2$, lies between zero and the energy $\Delta E_1$ radiated in the first passage.
The quantities set by the periastron, $r_{\rm p}$, $v_{\rm p}$ and $\Delta E_1$, vary smoothly with the masses and eccentricity at 10\,Hz, and are as well constrained as these.
So is the largest relative velocity at infinity at which a capture is possible, $v_{\max} = (2\Delta E_1/\mu)^{1/2} = 2660^{+740}_{-920}$\,km/s.

Similarly, the number of periastron passages before merger, $N_{\rm p}$, changes smoothly with the eccentricity: a change of the eccentricity at 10\,Hz by $\delta e \simeq 6 \times 10^{-4}$ (for the maximum-likelihood sample), or of the anomaly at 10\,Hz by $2\pi$, adds or removes only one periastron passage (about $0.4\%$ of the median value of $N_{\rm p}$).
Over each such change, instead, the fraction $\xi \equiv E_\infty/\Delta E_1 \in (0, 1]$ runs through its whole range.
Since $\delta e$ is far below the uncertainty on the eccentricity, the likelihood is flat in $\xi$, and any prior that is smooth on the scale of $\delta e$, such as a uniform or log-uniform prior on $e$, makes $\xi$ uniformly distributed.
The relative velocity at infinity, $v_\infty = v_{\max}\,\xi^{1/2}$, is therefore distributed as
\begin{equation}
p(v_\infty|d) = \left\langle \frac{2 v_\infty}{v_{\max}^2}\, \Theta(v_{\max} - v_\infty) \right\rangle,
\end{equation}
where the average is over the posterior of $v_{\max}$.
This is what we find for the posterior samples: the posterior on $\xi$ is uniform and independent of the quantities set by the periastron (Fig.~\ref{fig:corner_capture}), so the data bound $v_\infty$ from above, through $v_{\max}$, while its distribution below $v_{\max}$ reflects the prior.
The same holds for $e_\infty$, $b_\infty$, and the time of the first passage $ t_{\rm p} $, which also depend on $\xi$: the data carry no information on them beyond that on the quantities set by the periastron (cf.\ Ref.~\cite{Plunkett:2026aiq} for an analogous question for the individual spins).
This would change for a measurement of the eccentricity more precise than $\delta e$, which a source like that of GW200129 could in principle reach with next-generation detectors (Sec.~\ref{sec:nextgen}).

The orbital angular momentum at infinity behaves differently.
By definition, $L_\infty = b_\infty p_\infty$, with $p_\infty \simeq \mu v_\infty$ at these velocities.
At leading (Newtonian) order, the incoming orbit of these nearly parabolic encounters has $L_\infty^2 \simeq 2 G M^{\rm src} \mu^2 r_{\rm p}$; for the source of GW200129, $L_\infty$ of the backward evolution is larger than this estimate by $\simeq 4\%$, because of relativistic corrections at $r_{\rm p} \simeq 27\,GM^{\rm src}/c^2$.
$L_\infty$ is therefore fixed by the periastron and is as well constrained as $r_{\rm p}$, although $b_\infty$ and $v_\infty$ separately are not (Fig.~\ref{fig:corner_capture}).
Reference~\cite{Anselmo:2026ygh} proposed a closely related quantity for the population inference of eccentric binaries: the Newtonian orbital angular momentum in the zero-frequency limit of the orbit-averaged GW-driven evolution, $\bar L_0 = \mu\,[G M^{\rm src} a (1 - e^2)]^{1/2}$ for $e \to 1$, which remains finite in this limit, with $a$ the orbital semimajor axis.
Evaluated with the leading-order evolution of Ref.~\cite{Peters:1964zz} from the eccentricity at 10\,Hz, $\bar L_0$ is smaller than $L_\infty$ by $\simeq 5\%$ for the source of GW200129.

Together with $E_\infty$, $L_\infty$ specifies the asymptotic orbit; of the two, only $L_\infty$ is constrained by the data, whereas $E_\infty = \xi\,\Delta E_1$ is only bounded by $\Delta E_1$.
Both $r_{\rm p}$ and $v_{\max}$ carry the same information as $L_\infty$: at fixed masses, they are monotonic functions of it, with $r_{\rm p} \simeq L_\infty^2/(2 G M^{\rm src} \mu^2)$ and, at leading order, $v_{\max} \propto \nu^{1/2} (c^2 r_{\rm p}/G M^{\rm src})^{-7/4}$~\cite{1989ApJ...343..725Q,OLeary:2008myb,Gondan:2020svr}.
Any of the three could therefore serve as a variable for population inference, free of the choice of a reference frequency, each with a direct interpretation: in the regime of strong gravitational focusing, captures are uniformly distributed in $r_{\rm p}$ below a maximum set by the relative velocity, with a shape independent of the environment~\cite{Rozner:2026jtj}, whereas $v_{\max}$ bounds the relative velocity at infinity of the captured pair, and is the quantity through which the eccentricity distribution depends on the velocity dispersion in a capture model~\cite{Gupte:2026whi}.

\subsection{Formation environment}
\label{sec:capture_env}

In an environment with one-dimensional velocity dispersion $\sigma$, and assuming the dispersion is uniform throughout the environment, the relative velocities at infinity of the captured pairs follow $p(v_\infty|\sigma) \propto v_\infty^{3/7} e^{-v_\infty^2/4\sigma^2}$, with median $\simeq 1.3\,\sigma$~\cite{Gupte:2026whi}.
The bound $v_\infty < v_{\max}$ is satisfied for the velocity dispersions of GCs ($\sigma \simeq 1$--$20$\,km/s~\cite{Baumgardt:2018pyl}) and of NSCs ($\sim 20$--$200$\,km/s~\cite{Neumayer:2020gno,Baldassare:2022vxl}), as well as for the higher velocities, $\sim 10^3$\,km/s, of captures within $\sim 0.01$\,pc of the massive BH of a galactic nucleus~\cite{OLeary:2008myb,Gondan:2017wzd}.
Moreover, since $r_{\rm p} \ll G M^{\rm src}/v_\infty^2$ for all these velocities, gravitational focusing makes the periastron distance uniformly distributed up to a maximum set by $v_\infty$~\cite{Rozner:2026jtj}, so the well-constrained $r_{\rm p}$ does not distinguish between these environments either.
Under the single--single capture hypothesis, the source of GW200129 is therefore consistent with a capture in a GC, in an NSC, or near the massive BH of a galactic nucleus.
Distinguishing between them would require a source with a lower eccentricity, captured close to the largest periastron distance allowed by its relative velocity, or a population of eccentric events~\cite{Zevin:2021rtf,Zeeshan:2026pga,Gupte:2026whi}.

\bibliographystyle{JHEP}
\bibliography{../references/references}

\end{document}